\documentclass[11pt,a4paper]{article}
\usepackage[margin=24mm,top=22mm,bottom=24mm,footskip=12mm]{geometry}
\usepackage[T1]{fontenc}
\usepackage{newtxtext}
\usepackage{amsmath}
\usepackage{newtxmath}

\usepackage{graphicx,booktabs,array,xcolor}
\usepackage{microtype}
\usepackage[authoryear,round]{natbib}
\usepackage{caption}
\usepackage{xurl}
\usepackage{hyperref}
\usepackage{bookmark}
\definecolor{ink}{HTML}{193B4D}
\definecolor{accent}{HTML}{176A80}
\definecolor{tkbg}{HTML}{F1F6F8}
\hypersetup{colorlinks=true,linkcolor=ink,citecolor=accent,urlcolor=accent,
  pdfdisplaydoctitle=true,bookmarksnumbered=true,
  pdftitle={When Do Extreme Node Labelings Yield Extreme Network Measurements? Evidence from Ethereum Stablecoin Transfers},
  pdfauthor={Zhang Sheng, Benrui Chen, Shengrong Zhu, Yiran Huang, Shengchen Duan, Shen Wang, Bin Fu}}
\providecommand{\doi}[1]{\url{https://doi.org/#1}}
\providecommand{\eprint}[2][]{\href{https://arxiv.org/abs/#2}{arXiv:#2}}
\providecommand{\urlprefix}{}
\newsavebox{\tkbox}
\newenvironment{takeawaybox}{%
  \par\medskip\noindent
  \begin{lrbox}{\tkbox}%
  \begin{minipage}{\dimexpr\linewidth-20pt\relax}\small\raggedright
}{%
  \end{minipage}\end{lrbox}%
  \begingroup\setlength{\fboxsep}{9pt}%
  \colorbox{tkbg}{\usebox{\tkbox}}%
  \endgroup\par\medskip
}
\title{When Do Extreme Node Labelings Yield Extreme Network Measurements? Evidence from Ethereum Stablecoin Transfers}
\author{Zhang Sheng, Benrui Chen, Shengrong Zhu, Yiran Huang, Shengchen Duan, Shen Wang, Bin Fu}
\date{}
\makeatletter
\renewcommand{\maketitle}{%
  \begingroup\centering
  {\fontsize{20}{23}\selectfont\bfseries\color{ink}%
    When Do Extreme Node Labelings Yield\\
    Extreme Network Measurements?\par}
  \vspace{5pt}
  {\fontsize{15}{18}\selectfont Evidence from Ethereum Stablecoin Transfers\par}
  \vspace{14pt}
  {\large Zhang Sheng\textsuperscript{1,*,$\dagger$},\quad
    Benrui Chen\textsuperscript{1,$\dagger$},\quad
    Shengrong Zhu\textsuperscript{1},\quad
    Yiran Huang\textsuperscript{1}\par
    \vspace{3pt}
    Shengchen Duan\textsuperscript{2},\quad
    Shen Wang\textsuperscript{3},\quad
    Bin Fu\textsuperscript{1,*}\par}
  \vspace{9pt}
  {\small
    \textsuperscript{1}School of Information Engineering, Shaoxing Vocational \& Technical College, Shaoxing, China\par
    \textsuperscript{2}Singapore Management University, Singapore\par
    \textsuperscript{3}City University of Hong Kong, Hong Kong, China\par}
  \vspace{5pt}
  {\footnotesize
    \textsuperscript{$\dagger$}These authors contributed equally to this work.\qquad
    \textsuperscript{*}Corresponding authors:
    \href{mailto:dcszhang@foxmail.com}{dcszhang@foxmail.com},
    \href{mailto:fub@sxvtc.com}{fub@sxvtc.com}\par}
  \endgroup
  \vspace{10pt}
  {\color{accent}\hrule height .75pt}
}
\makeatother
\begin{document}
\maketitle
\pdfbookmark[1]{Abstract}{abstract}
\begin{abstract}
\noindent Across social and financial networks, researchers track cross-group link shares. When node labels are uncertain, one intuitive check places all ambiguous nodes in one group, then the other. Yet extreme node labelings need not yield extreme network measurements. Both uniform extremes treat links between ambiguous nodes as internal and can offset opposing shifts across nodes. Directional cross-group flow forms a directed cut, whose maximization is generally NP-hard. Given a fixed positive denominator, fixed nonnegative weights, and independently assignable groups, a linear-time necessary and sufficient test determines whether uniform labelings attain both single-period bounds. Even when they do so in each period, they can miss a reversal, so we bound changes over shared cross-period labelings. We evaluate our method on 83,714 stablecoin transfers across 550 Ethereum blocks, where hybrid accounts exhibit wallet and contract features. On known-state records, both uniform labelings show a rising wallet-to-contract share, but another shared address labeling drops it from 14.08\% to 7.25\%. For USDT transactions, estimated contract-involvement upper limits stay below half in both periods (32.83\% and 36.38\%) after accounting for labeling, missing states, block sampling, and multiple comparisons. Our framework identifies robust claims and distinguishes when further labeling or sampling evidence is needed.

\end{abstract}

\section{Introduction}\label{sec:1}

Do cross-group contacts make up a growing share of daily interactions? Is inter-regional research collaboration taking a larger share of joint work? Are transfers from personal to institutional accounts rising as a fraction of payment flows? Each question tracks changes in the share of links between distinct groups. Computing that share requires both observed links and node group labels. Even when every link is recorded completely, some node labels remain uncertain because records are missing or definitions conflict. A multi-campus university, for example, may fall into different regions depending on whether it is assigned to its main campus or to the site of the study. \textbf{When all links are observed accurately while some node labels remain uncertain, how much confidence can we place in the observed trend?}

Studies in several fields test sensitivity by placing all uncertain nodes in one group and then in the other, as in research on partner vaccination similarity~\citep{r26} and open-source developer centrality~\citep{r27}. Can both extreme checks agree and still miss a reversal? Our recalculation of a published systematic-review authorship dataset~\citep{r28} shows that they can: even when both uniform labelings give the same group ranking, another consistent labeling of individual authors reverses it. Prior network studies examine how predicted-label errors distort homophily estimates~\citep{r14} and how fixed group sizes constrain undirected mixing patterns~\citep{r15}. Here we hold observed directed links and weights fixed to answer three linked questions. When do two extreme labelings attain the full measurement bounds? Across periods, which changes can consistent labelings actually realize? Even when a claim holds, which assumptions sustain it, and do they survive shifts in the observed sample?

In many datasets, missing labels can be filled in with extra records. Ethereum raises a sharper structural issue: two analysts can agree fully on an account's state at the time of a transfer and still place it on opposite sides. Activated in May 2025, Ethereum's EIP-7702 upgrade~\citep{r05,r06} lets ordinary wallets attach delegation code pointing to external programs while keeping private-key signing capability. Under bytecode-presence rules, these \textbf{hybrid accounts} count as contracts; under key-control rules, they remain wallets. Suppose a report makes two claims: (i) for USDT, USDC, and DAI combined, the wallet-to-contract share of transfer records rose over time; and (ii) most USDT transfer records involve smart contracts. Switching all hybrid accounts from contracts to wallets flips the majority claim in (ii), but both uniform calculations still show an increase in (i). \textbf{Is that upward trend therefore more reliable?}

\textbf{In directed networks, extreme node labelings need not yield extreme network measurements.} Fig. 1 shows why using three transfers with two hybrid accounts, A and B. In Fig. 1(a), an ordinary wallet sends tokens to A (record 1), and A sends tokens to an ordinary contract (record 2) and to B (record 3). For wallet-to-contract transfers (Fig. 1(b)), labeling both A and B as wallets counts only record 2, whereas labeling both as contracts counts only record 1. The total stays at one even though the counted record changes. \textbf{Both uniform checks also omit record 3 between the two hybrid accounts.} If A is labeled a wallet and B a contract, records 2 and 3 both count. That brings the total to two, above both uniform extremes. For transfers with at least one contract endpoint (Fig. 1(c)), moving nodes from wallet to contract never drops a record already counted. That monotonicity guarantees that uniform labelings attain both bounds (1 and 3).

\begin{figure}[htbp]
\centering
\includegraphics[width=0.98\textwidth]{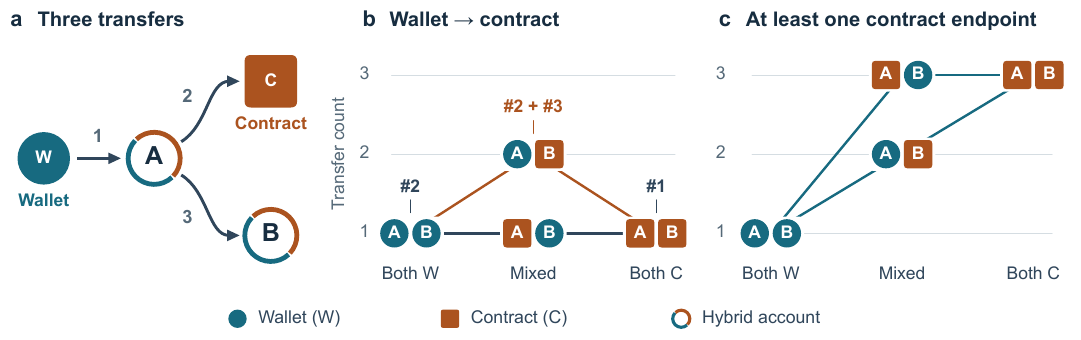}
\caption{\textbf{Counts for the same transfers under four labelings.} (a) Numbers identify records. Two-color rings denote hybrid accounts. (b) Wallet-to-contract transfers. (c) Transfers with at least one contract endpoint. ``Mixed'' covers both ways of assigning A and B to opposite sides. Lines connect labelings that differ at one node.}\label{fig:1}
\end{figure}

Tracking network change over time introduces an opposite pitfall even when single-period bounds are exact. Suppose one account receives a single transfer from an ordinary wallet in each of two periods. Labeling it a contract sets the wallet-to-contract share to 100\% in both periods, whereas labeling it a wallet sets both shares to 0\%. Subtracting separate per-period extrema yields an interval from $-$100 to +100 percentage points, but requiring one consistent label fixes the true change at zero. Together, these examples illustrate two opposite measurement risks: checking too few labelings can miss counterexamples, while permitting contradictory label switches can discard valid claims. We build an offline robustness framework (implemented in \texttt{HybridAudit}\footnote{Source code, tests, and documentation are available at \url{https://github.com/dcszhang/hybrid-account-audit}.} and its accompanying optimization routines) to compute measurement bounds, identify critical consistency requirements, and test conclusion stability. This paper makes four contributions:

\textbf{(1) A linear-time test for extreme labelings.} We model directional cross-group flow as a directed cut~\citep{r07}, whose exact maximization is generally NP-hard~\citep{r08}. Building on submodular endpoint optimality~\citep{r29,r30} and variable-fixing rules in binary optimization~\citep{r18}, we derive a linear-time necessary and sufficient criterion under fixed positive denominators, fixed nonnegative weights, and independently assignable group labels. Starting from the higher uniform labeling (either one in a tie), if no individual group change increases the share, no combination of changes can. One network scan therefore determines whether two uniform labelings attain both single-period bounds.

\textbf{(2) Exact bounds on cross-period changes.} Subtracting earlier-period shares can introduce negative coefficients that break the nonnegativity condition behind our single-period test. We formulate a unified model in which researchers specify which groups must retain their labels across periods and directly compute attainable change bounds. Drawing on shared graph partitioning~\citep{r31} and variable elimination~\citep{r19}, we recover concrete, replayable labelings attaining each bound so analysts can inspect the exact links driving a reversal. Independent mixed-integer optimization confirmed all 48 bounds across 24 fixed-sample problems.

\textbf{(3) Minimum assumptions for network claims.} Unlike single-period checks, cross-period consistency requirements need not be submodular: two requirements that leave both measurement bounds unchanged in isolation can jointly determine the direction of change. We derive an attainable upper bound linking the number of indispensable requirements to the guaranteed increase. We then determine how few groups must retain their labels across periods to sustain a claim, and test whether one fixed assumption set preserves the full model's conclusion under leave-one-block-out perturbations.

\textbf{(4) Robustness assessment and verification requirements.} We combine historical account-state reconstruction, exact labeling bounds, and stratified block-sampling inference to identify claims that remain dependent on account labels, cross-period consistency requirements, or sampling evidence. Drawing on nonadaptive query theory~\citep{r20,r33}, we further show that under independent group choices and accurate verification, a fixed verification list guarantees a threshold decision if and only if it covers every pivotal group. We then establish lower bounds on its required size in observed networks.

Returning to the stablecoin report, we apply this framework to 83,714 stablecoin transfers across a stratified sample of 550 Ethereum mainnet blocks from two periods. On records with known endpoint states (known-state records), both uniform labelings show a rising wallet-to-contract share. Under address-based labeling, distinct hybrid addresses may differ while each retains one label across both periods. Under that rule, one shared labeling drops the share from 14.08\% to 7.25\%. Of that 6.83-percentage-point decline, 6.09 percentage points come from transfers between hybrid accounts omitted by both uniform checks.

Switching to delegation-target grouping, where hybrid accounts pointing to the same program address share one label, shows the opposite pitfall. Subtracting exact single-period extrema yields a change interval from $-$0.858 to +5.910 percentage points, which crosses zero and leaves the direction unsettled. Requiring each delegation target to retain one label across periods narrows the attainable range to +0.157 to +4.961 percentage points and confirms a sample increase across every admissible labeling. No cross-period consistent labeling can realize the decline suggested by separate bounds.

Does this sample increase require consistency from every delegation target? Among the 40 active recurring targets affecting this direction, establishing the original-sample rise requires at least 10 consistent targets, including one indispensable target that leaves both bounds unchanged when constrained alone. Three minimum 10-target sets exist. Across 550 single-block omissions, however, all three fail together in 90 runs where the full model still guarantees an increase. Matching the full model's decision across the original sample and every single-block omission with one fixed set requires at least 14 targets.

Separating the remaining two layers of uncertainty clarifies the result further. Even under full delegation-target consistency, restoring records with unresolved endpoint states keeps the minimum sample gain positive (+0.044 percentage points). Once stratified block-sampling variation is included, however, the adjusted lower limit drops to $-$4.047 percentage points; the population trend remains undetermined.

For the report's second claim, whether most USDT transfers involve smart contracts, robustness depends on the counting unit. Counting individual transfer records, switching hybrid accounts from contracts to wallets lowers the earlier known-state share from 55.94\% to 36.34\%, crossing 50\%. Our pivotal-group criterion further shows that checking only a small fixed shortlist of delegation targets cannot guarantee a majority decision.

\textbf{A different question arises when the unit of interest is the transaction itself}, since one transaction can produce many transfer records. Counting each USDT-bearing transaction once if any of its USDT transfers involves a contract leads to a very different robustness outcome. Even if every hybrid account and every unresolved endpoint is labeled as a contract, the approximate upper limits after block-sampling and multiple-comparison adjustments stay well below half in both periods (\textbf{32.83\%} and \textbf{36.38\%}). For this transaction-level claim, label verification can stop.

These results show that different claims over the same network and uncertain nodes can exhibit very different robustness. Our framework computes attainable measurement bounds, identifies the fewest assumptions needed to sustain a claim, and tests whether those assumptions survive sample perturbations. Under limited verification and data budgets, analysts can thus distinguish conclusions that already hold from cases where additional evidence can still alter the answer.

\section{Background and Related Work}\label{sec:2}

\subsection{Ethereum Transfer Networks, Counting Units, and Hybrid Accounts}\label{sec:2.1}

Stablecoin transfers on Ethereum form a directed, weighted multigraph recorded through ERC-20 \texttt{Transfer} logs~\citep{r09}. Each log specifies a sender, a recipient, and an integer amount for a designated token contract (USDT, USDC, or DAI). A transfer log differs from the outer blockchain transaction~\citep{r10}. Suppose an authorized spender P initiates a transaction calling a token contract's \texttt{transferFrom} method on behalf of account A~\citep{r09}. Then P and the token contract appear on the outer transaction, while A and the destination appear in the \texttt{Transfer} log. Our main analysis uses positive-value logs between nonzero addresses.

Because one transaction can emit many \texttt{Transfer} logs, activity shares depend on the counting unit. Suppose a block contains two transactions: the first emits ten USDT logs (one touching a contract), and the second emits one USDT log (touching no contract). On these eleven logs, log-level counting yields 1/11. Transaction-balanced counting averages the per-transaction shares to obtain (1/10 + 0)/2 = 1/20. Under transaction-any counting, a transaction qualifies if any of its logs touches a contract, which gives 1/2. Prior stablecoin studies note related granularity choices, separating multi-transfer transactions~\citep{r03}, netting intra-transaction flows~\citep{r12}, or filtering small transfers~\citep{r13}. Here we hold each counting rule fixed and examine how account labels alter the resulting claims.

Ethereum's May 2025 Pectra upgrade activated EIP-7702~\citep{r05,r06}, which introduces hybrid accounts. Unlike an ERC-20 spending allowance, an EIP-7702 delegation writes a 23-byte designator into an externally owned account's code field. That designator pairs the prefix \texttt{0xef0100} with a 20-byte delegation target, allowing calls to the account to execute target bytecode in its own storage context. Under bytecode-presence rules, delegated accounts look like contracts; under key-control rules, they remain wallets. Since delegations persist across transactions and can change within a block, we evaluate account states at the time of each transfer rather than at block end, keeping unresolvable states in a separate unknown category.

Once hybrid accounts are identified, analysts must still choose a grouping constraint specifying which endpoints share a label. Grouping by address assigns one consistent label to each hybrid address across time, while grouping by delegation target assigns one shared label to all hybrid accounts pointing to the same program address. In Fig. 1, if A and B share one delegation target, target-based grouping eliminates both mixed assignments in Fig. 1(b). That fixes the wallet-to-contract share at 1/3 while leaving the monotone bounds in Fig. 1(c) at 1 to 3 records (1/3 to 1). Because distinct addresses share targets and a single address can switch targets over time, the address and target constraint families do not nest.

\subsection{Related Work and Research Questions}\label{sec:2.2}

Testing sensitivity by placing all uncertain nodes in one group and then the other appears across domains, including partner vaccination studies~\citep{r26} and open-source developer analyses~\citep{r27}. Even without graph edges, agreement between those two uniform checks can hide a reversal. Using Tables 2 and 3 of \citet{r28}, we recalculated women's shares of authorship positions for first-and-corresponding authors. Classifying all unknown-gender entries as men puts Cochrane reviews ahead by 4.10 percentage points, and classifying all as women keeps them ahead by 1.94 percentage points. Because unknown-gender authors in the two sets did not overlap, assigning them as men in Cochrane reviews and as women elsewhere preserves per-author consistency but puts Cochrane 0.59 percentage points behind. For non-first corresponding authors, by contrast, Cochrane leads by at least 9.30 percentage points under every admissible labeling. Directed networks amplify this failure: relabeling one node can add incoming links while removing outgoing ones, and links between ambiguous nodes vanish from both uniform extremes.

In blockchain measurement, account labels underpin payment screening~\citep{r01}, directional flow splits~\citep{r02,r04}, hybrid-account risk audits~\citep{r11}, and transaction graph modeling~\citep{r25}. An earlier preprint of this work~\citep{r17} quantified how switching between two uniform rules shifts stablecoin metrics and downstream displays. Across network science more broadly, Berry et al. showed that predicted node labels can distort homophily estimates depending on network position~\citep{r14}, while Singhal et al. quantified uncertainty when inferring unobserved network topology~\citep{r24}. We address the complementary problem: when every transfer link is observed accurately and both uniform rules agree, can admissible labelings still overturn the conclusion? Closer to our bounding approach, Cinelli et al. constrained undirected mixing patterns under fixed group sizes~\citep{r15}, and Li and Zhang used minimum cuts to maximize same-label edges under partial labels~\citep{r16}. Our setting preserves edge direction and weight with no group-size quotas, distinguishing wallet-to-contract from contract-to-wallet flows.

In a directed network, edges pointing from one group to the other form a directed cut~\citep{r07}, whose exact maximization is generally NP-hard~\citep{r08}. Nonnegative directed cuts are submodular: starting from a uniform labeling, moving additional nodes to the opposite side yields diminishing or unchanged marginal gains. Building on submodular optimality~\citep{r29,r30} and binary variable fixing~\citep{r18}, we turn this property into a one-pass linear-time test. The test certifies whether two uniform labelings attain both single-period bounds and pinpoints a counterexample group whenever they do not. Across two periods, subtracting separate single-period intervals loses tightness because it lets an account switch labels between periods. On a single identical wallet-to-hybrid transfer in both periods, separate intervals range from 0\% to 100\% each (allowing $-$100 to +100 percentage points), while any shared labeling fixes the change at zero. Extending multi-graph shared partitions~\citep{r31} and variable elimination~\citep{r19}, we optimize cross-period changes directly over shared labelings.

Recent graph-mining work also examines constrained node re-labeling and cross-layer consistency. \citet{r34} study constrained refinement of initial partitions derived from noisy metadata, optimizing densest subgraphs and maximum cuts under a budget of node changes. \citet{r35} show that labeling tie strengths independently per layer creates contradictions and formulate consistent cross-layer labeling models. Rather than seeking a single optimal partition or consistent labeling, we ask the converse robustness question: which discovered network patterns hold under every admissible labeling, and how few cross-period consistency assumptions are needed to sustain them?

Finally, even when a claim holds across all admissible labelings, analysts need to know which assumptions sustain it. Drawing on breakdown frontiers in partial identification~\citep{r32}, we distinguish two tasks. Label verification asks whether a group is a wallet or a contract. Boolean sensitivity and nonadaptive query theory~\citep{r20,r33} show that a fixed verification list guarantees a decision only if it covers every pivotal group. Cross-period consistency instead requires only that a group keep the same label across periods, without identifying which side it occupies. Three linked questions follow. When do two extreme labelings suffice for a single-period range, and which cross-period changes are attainable under a shared labeling? Finally, how few consistency conditions sustain a claim when the observed block sample shifts? Section 3 develops the formal framework to address these three questions.

\begin{table}[htbp]
\centering
\caption{Comparison with closely related research streams.}\label{tab:1}
\footnotesize
\setlength{\tabcolsep}{4pt}
\renewcommand{\arraystretch}{1.15}
\begin{tabular}{@{}>{\raggedright\arraybackslash}p{0.27\textwidth}>{\raggedright\arraybackslash}p{0.32\textwidth}>{\raggedright\arraybackslash}p{0.35\textwidth}@{}}
\toprule
\textbf{\hspace{0pt}Research stream} & \textbf{\hspace{0pt}Primary capability of prior work} & \textbf{\hspace{0pt}Advance in this paper} \\
\midrule
Label uncertainty \& on-chain measurement~\citep{r01,r02,r03,r04,r14,r15,r16,r17,r24} & Quantify predicted-label bias, undirected fixed-size mixing bounds, or fixed rule shifts & Hold directed links and weights fixed without size quotas; test whether any admissible labeling overturns a directional claim \\
Submodular optimization \& variable fixing~\citep{r18,r29,r30} & Characterize endpoint optimality and variable-fixing rules in binary optimization & Derive a linear-time necessary and sufficient test for single-period directed cuts and output a witness group on failure \\
Shared partitioning, refinement \& consistency~\citep{r19,r31,r34,r35} & Find common partitions, refine cuts under node budgets, or construct consistent cross-layer labelings & Bound cross-period share changes directly under chosen consistency constraints and replay extreme labelings, avoiding both pitfalls \\
Partial identification \& breakdown frontiers~\citep{r32} & Characterize assumption boundaries and inference in partial identification & Establish non-submodular synergy, minimum discrete consistency sets, an attainable trade-off ceiling, and block-perturbation stability \\
Boolean sensitivity \& nonadaptive queries~\citep{r20,r33} & Characterize pivotal variables required for nonadaptive function evaluation & Apply pivotal-group characterization to directed-network threshold audits and establish empirical verification lower bounds \\
\bottomrule
\end{tabular}
\end{table}

\newpage
\section{Model and Methods}\label{sec:3}

To test whether the share of wallet-to-contract transfers rose, we look for the labeling least favorable to that claim. Even at the smallest attainable change, does the later share still exceed the earlier one? If so, which accounts must keep the same label across periods to sustain that conclusion? Starting from a ledger small enough to check by hand, this section develops a general framework for testing claim robustness and assumption dependence.

\subsection{Illustrative Counterexample: How Uniform Extremes Miss a Reversal}\label{sec:3.1}

Consider hybrid accounts A and B from Fig. 1 in an illustrative ledger with 100 equally weighted records in each of two periods. The earlier period contains 10 known wallet-to-contract transfers and 5 transfers from A to B, while the later period contains 12 and 1, respectively. The remaining 85 and 87 records are transfers between ordinary wallets. Suppose A and B may take different labels, with each keeping one label across both periods. Labeling both as wallets or both as contracts excludes all transfers from A to B. Both uniform extremes therefore give the exact same rise from 10\% to 12\% (+2 percentage points; Table 2).

\begin{table}[htbp]
\centering
\caption{Change in the wallet-to-contract share under different labelings. Illustrative ledger with 100 equally weighted records per period. Each row applies one labeling shared across both periods.}\label{tab:2}
\footnotesize
\setlength{\tabcolsep}{6pt}
\renewcommand{\arraystretch}{1.15}
\begin{tabular}{@{}llrrr@{}}
\toprule
\textbf{\hspace{0pt}Label of A} & \textbf{\hspace{0pt}Label of B} & \textbf{\hspace{0pt}Earlier share} & \textbf{\hspace{0pt}Later share} & \textbf{\hspace{0pt}Change (pp)} \\
\midrule
Wallet & Wallet & 10\% & 12\% & +2 \\
Contract & Contract & 10\% & 12\% & +2 \\
Wallet & Contract & 15\% & 13\% & $-$2 \\
Contract & Wallet & 10\% & 12\% & +2 \\
\bottomrule
\end{tabular}
\end{table}

Labeling A a wallet and B a contract, however, adds 5 transfers in the earlier period and only 1 in the later period. That 4-record difference outweighs the original 2-record gain and turns the rise into a decline from 15\% to 13\%. Both uniform labelings miss this reversal because they keep transfers between A and B internal to one group. Those edges enter the count only when A and B occupy opposite sides. By contrast, suppose A and B point to the same program address and must share a label. Only the first two rows of Table 2 remain admissible, and both show a +2 percentage-point rise. The ledger stays fixed; the set of admissible labelings decides whether the claim holds.

\subsection{Formal Model and Claim Robustness}\label{sec:3.2}

In Table 2, one of the four labelings overturns the rising-share claim, while none overturns the claim that both shares stay below half. We therefore define robustness for a specific claim. \textbf{Holding observed records, counting unit, denominator, and labeling constraints fixed, a claim is robust to account labeling if every admissible labeling supports it.} This section models records whose endpoint states are known; Section 4 incorporates missing historical states and block sampling. Let $W$ denote wallets and $C$ denote contracts. Accounts without code stay in $W$, ordinary contracts stay in $C$, and hybrid accounts or endpoints that must share a label form a variable group. An address carries its hybrid label only while delegated. Table 3 summarizes the four grouping rules studied here; under record-endpoint grouping, both endpoints of a self-transfer still share one label.

\begin{table}[htbp]
\centering
\caption{Grouping rules and cross-period consistency requirements for hybrid accounts.}\label{tab:3}
\footnotesize
\setlength{\tabcolsep}{4pt}
\renewcommand{\arraystretch}{1.15}
\begin{tabular}{@{}>{\raggedright\arraybackslash}p{0.17\textwidth}>{\raggedright\arraybackslash}p{0.26\textwidth}>{\raggedright\arraybackslash}p{0.24\textwidth}>{\raggedright\arraybackslash}p{0.25\textwidth}@{}}
\toprule
\textbf{\hspace{0pt}Grouping rule} & \textbf{\hspace{0pt}Contents of each variable group} & \textbf{\hspace{0pt}Full cross-period consistency} \\
\midrule
Uniform & All hybrid accounts in one group & One label applies in both periods \\
By address & All hybrid appearances of the same address & Each address keeps one label across periods, even if its target changes \\
By delegation target & All hybrid accounts pointing to the same program address & Each target keeps one label across periods \\
By record endpoint & One hybrid address within one transfer log & No shared label required across records or periods \\
\bottomrule
\end{tabular}
\end{table}

We represent each transfer as a directed edge from sender to recipient. Let ${E}_{t}$ be the transfer records in period t, and let ${u}_{e}$ and ${v}_{e}$ denote the sender and recipient groups of record e. The binary variable ${x}_{i}^{(t)}$ equals 1 if group i is labeled $W$ in period t and 0 if labeled $C$. Each record carries a fixed nonnegative weight ${w}_{e}$, determined by the block sampling design in Section 4.1 and set to 1 in our examples. With total weight ${D}_{t}={\sum }_{e\in {E}_{t}}{w}_{e}>0$, the wallet-to-contract weight and share are
\begin{equation}\label{eq:1}
\begin{aligned} {F}_{t}({x}^{(t)}) & =\sum_{e\in {E}_{t}}{w}_{e}{x}_{{u}_{e}}^{(t)}(1-{x}_{{v}_{e}}^{(t)}), \\ {R}_{t}({x}^{(t)}) & =\frac{{F}_{t}({x}^{(t)})}{{D}_{t}}. \end{aligned}
\end{equation}
The indicator product equals 1 only when the sender is labeled $W$ and the recipient $C$. Reverse, self-, and within-group transfers remain in the denominator. Relabeling therefore alters the numerator while keeping the records and denominator fixed.

Using subscripts 0 and 1 for the earlier and later periods, let $N$ be the set of variable groups appearing in both periods. Suppose a subset $S\subseteq N$ must keep the same label across periods. Letting ${\mathcal{X}}_{0}$ and ${\mathcal{X}}_{1}$ denote the sets of labelings satisfying fixed labels and grouping rules in each period, the set of admissible labeling pairs is
\begin{equation}\label{eq:2}
\mathcal{X}(S)=\{({x}^{(0)},{x}^{(1)})\in {\mathcal{X}}_{0}\times {\mathcal{X}}_{1}:{x}_{i}^{(0)}={x}_{i}^{(1)},\;\forall i\in S\}.
\end{equation}
In Table 2, $S=\emptyset$ lets A and B change labels between periods, $S=\{A\}$ fixes consistency only for A, and $S=\{A,B\}$ yields the four rows of Table 2. Requiring consistency allows a group to be a wallet in both periods or a contract in both. Analysts can therefore test consistency conditions without knowing which side a group belongs on.

\subsection{Single-Period Extrema, Directed Cuts, and a Linear-Time Test}\label{sec:3.3}

With $n$ independently assignable variable groups in one period, there are ${2}^{n}$ possible labelings. Whether the two uniform labelings already attain both extrema depends on the metric. For transfers touching at least one contract (Fig. 1(c)), moving any group from $W$ to $C$ can only add records and never drops one already counted.

\textbf{Proposition 1 (Extrema of monotone measures).} Suppose that throughout the full binary labeling space, moving any variable group from $W$ to $C$ never decreases a metric. If both uniform labelings are admissible, assigning all variable groups to $W$ attains the minimum and assigning all to $C$ attains the maximum.

All three contract-involvement counting rules in Section 2.1 satisfy Proposition 1. In the Table 2 ledger, the contract-involved share ranges over 10\%--15\% in the earlier period and 12\%--13\% in the later period. Checking both upper bounds suffices to confirm both stay below half.

Monotonicity fails for the wallet-to-contract share. Moving group A from $W$ to $C$ adds incoming wallet transfers to the count while removing A's outgoing transfers to ordinary contracts. Merge all fixed wallets into a source node and all fixed contracts into a sink node, represent each variable group as a node, and sum parallel edge weights. Every labeling then forms a source-sink partition whose directed cut capacity equals the numerator in (1).

\textbf{Proposition 2 (Complexity of single-period extrema).} For a directional cross-group share with a fixed positive denominator and nonnegative edge weights, a minimum directed source-sink cut gives the exact minimum share in polynomial time~\citep{r07,r16}. Computing the exact maximum on a general network is NP-hard~\citep{r08}.

The maximization problem contains classical undirected Max-Cut as a special case. Replacing each undirected edge with two equal opposite arcs counts every cut edge exactly once from $W$ to $C$.

Even though exact maximization is hard in general, nonnegative directed cuts are submodular (Section 2.2)~\citep{r29}. Combining submodular endpoint optimality~\citep{r30} with binary variable fixing~\citep{r18} gives a one-pass necessary and sufficient test.

\textbf{Proposition 3 (Linear-time criterion for single-period bounds).} Assume a fixed positive denominator, fixed nonnegative record weights, and independently assignable variable groups. Start from the uniform labeling with the larger numerator (either one in a tie). Flip one group at a time, record the change in numerator, and restore it. If every single-group increment is nonpositive, the starting uniform labeling attains the global maximum and the opposite one attains the global minimum. If any increment is positive, neither uniform labeling attains the global maximum, and flipping that group yields a counterexample. For $n$ groups and $m$ records, the test runs in $O(n+m)$ time.

\begin{figure}[htbp]
\centering
\includegraphics[width=0.98\textwidth]{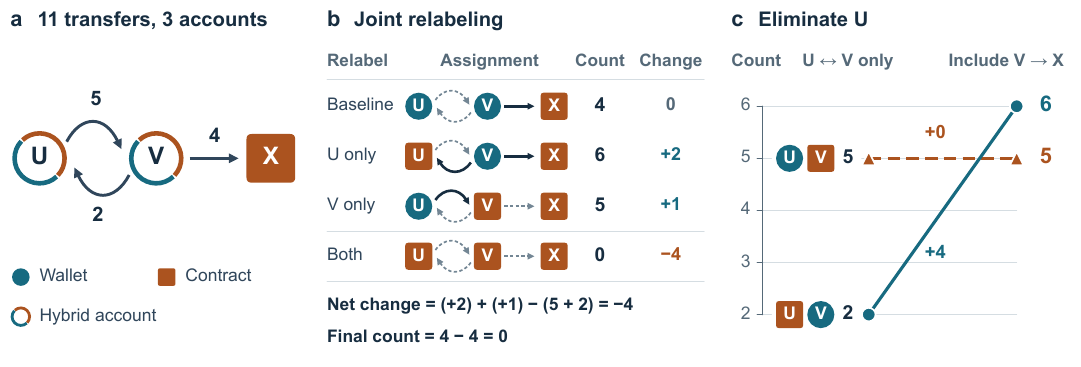}
\caption{\textbf{Single-group increments and variable elimination.} (a) An 11-transfer example with undetermined accounts U and V and fixed contract X. (b) Solid arrows count as wallet-to-contract and dashed arrows do not. Flipping U and V together subtracts all 7 transfers between them, giving a net change of $-$4. (c) Eliminating U stores the optimal U choice for each label of V before adding V$\rightarrow$X, recovering the global optimum of 6 (V wallet, U contract).}\label{fig:2}
\end{figure}

Fig. 2(a)--(b) illustrates the mechanism behind Proposition 3. With U and V initially wallets, only the 4 transfers from V to X count. Flipping U alone gains 2 and flipping V alone gains 1. Flipping both, however, turns all 7 transfers between U and V into contract-to-contract records. Each appeared once in the separate flips and must be subtracted once, giving (+2) + (+1) $-$ (5 + 2) = $-$4 and a final count of 0. In general, let ${d}_{i}$ denote the numerator gain from flipping group i alone, $T$ the set of groups flipped together, and ${c}_{ij}$ the total weight from group i to group j. The joint numerator change is
\begin{equation}\label{eq:3}
G(T)=\sum_{i\in T}{d}_{i}-\sum_{\begin{aligned} i,j\in T \\ i\neq j \end{aligned}}{c}_{ij}.
\end{equation}
The second sum subtracts every directed edge between distinct groups in $T$ once. Because edge weights are nonnegative, whenever all ${d}_{i}\leq 0$, adding elements to $T$ can neither raise the first sum nor reduce the subtracted sum. The empty set therefore attains the maximum and the full set attains the minimum. Conversely, any positive ${d}_{i}$ directly constructs a counterexample above both uniform readings. One scan over all records accumulates every ${d}_{i}$.

\subsection{Exact Cross-Period Bounds Under Shared Labelings}\label{sec:3.4}

Returning to Table 2, subtracting the earlier minimum (10\%) from the later maximum (13\%) suggests +3 percentage points, and subtracting 15\% from 12\% suggests $-$3 percentage points. Neither change is attainable, because attaining 13\% in the later period forces 15\% in the earlier period. Under a shared labeling, only $-$2 and +2 percentage points are possible. Under consistency set $S$, we define the attainable lower and upper bounds on the percentage-point change directly:
\begin{equation}\label{eq:4}
\begin{aligned} L(S) & =\min_{x\in \mathcal{X}(S)}\Delta (x), \\ U(S) & =\max_{x\in \mathcal{X}(S)}\Delta (x), \end{aligned}\;\text{with}\Delta (x)=100[{R}_{1}({x}^{(1)})-{R}_{0}({x}^{(0)})].
\end{equation}
Setting $S=\emptyset$ recovers independent per-period subtraction, whereas $S=N$ enforces consistency on all recurring groups. Whenever $S\subseteq T$, we have $\mathcal{X}(T)\subseteq \mathcal{X}(S)$, so
\begin{equation}\label{eq:5}
L(S)\leq L(T)\leq U(T)\leq U(S).
\end{equation}
Adding consistency conditions can only narrow or preserve the feasible range. Equation (5) reflects two opposite pitfalls: uniform checks can miss feasible counterexamples, while separate per-period bounds admit contradictory labelings.

Building on prior work on shared partitions across graphs~\citep{r31}, we optimize the cross-period difference directly over $\mathcal{X}(S)$. Groups in $S$ share one binary variable across both periods, while all other groups take period-specific labels. Because both denominators are fixed and positive, optimizing (4) reduces to optimizing
\begin{equation}\label{eq:6}
{D}_{0}{F}_{1}({x}^{(1)})-{D}_{1}{F}_{0}({x}^{(0)}).
\end{equation}
Earlier-period transfers enter the joint objective with negative coefficients, so the cross-period objective need not remain submodular. Even when both periods individually pass Proposition 3, the two uniform labelings can still miss a reversal in the direction of change (Appendix B.4).

We solve (6) exactly and recover extreme labelings via variable elimination~\citep{r19}. Fig. 2(c) shows the core idea. Rather than choosing a label for V while eliminating U, we store the best U score for each choice of V: 2 when V is a wallet, and 5 when V is a contract. Adding the 4 transfers from V to X updates those two branches to 6 and 5, and backtracking recovers the global optimum of 6 (V wallet, U contract). Greedily discarding the smaller branch 2 at step one would miss the global optimum. On general graphs, we eliminate the variable with the fewest current neighbors, breaking ties lexicographically. Letting $h$ denote the induced width (the maximum remaining neighbors at any step), each conditional table holds at most ${2}^{h}$ rows. Section 5 reports induced widths, runtimes, and independent mixed-integer verification on Ethereum transfer graphs.

\subsection{Constraint Synergy, Minimum Sufficient Sets, and a Trade-Off Bound}\label{sec:3.5}

Knowing that full consistency certifies an increase ($L(N)>0$) does not tell us which consistency conditions actually drive the result. Modify Table 2 by raising later-period A$\rightarrow$B transfers from 1 to 4 and reducing ordinary wallet transfers to 84, keeping 100 records per period. Both uniform labelings still show a rise from 10\% to 12\%. As Table 4 shows, imposing no constraint, A alone, or B alone leaves the feasible range unchanged at $-$3 to +6 percentage points. With A alone consistent, labeling A a wallet throughout while switching B from contract to wallet still counts 5 earlier A$\rightarrow$B records and 0 later ones. Imposing consistency on both A and B forces A$\rightarrow$B either into both periods (15\%$\rightarrow$16\%) or out of both (10\%$\rightarrow$12\%); the lower bound then rises to +1 percentage point.Define the marginal lower-bound gain of adding consistency for group i to $S$:
\begin{equation}\label{eq:7}
{g}_{i}(S)=L(S\cup \{i\})-L(S),\;i\notin S.
\end{equation}
By (5), ${g}_{i}(S)\geq 0$, and in Table 4 we have ${g}_{A}(\emptyset )=0$ yet ${g}_{A}(\{B\})=4$. This creates a clear structural contrast with Section 3.3. \textbf{Single-period relabeling is submodular (diminishing returns), while cross-period consistency constraints are generally non-submodular (synergistic).} Two constraints with zero individual effect can jointly certify a claim. Screening constraints solely by their individual gains from the empty set can therefore discard conditions indispensable to the joint conclusion.

\begin{table}[htbp]
\centering
\caption{Synergy between cross-period consistency conditions. Same ledger as Table 2 except that the later period has 4 transfers from A to B and 84 ordinary wallet-to-wallet transfers (down from 87). Neither condition alone moves either bound, but imposing both confirms an increase.}\label{tab:4}
\footnotesize
\setlength{\tabcolsep}{6pt}
\renewcommand{\arraystretch}{1.15}
\begin{tabular}{@{}llrrr@{}}
\toprule
\textbf{\hspace{0pt}Consistency set} & \textbf{\hspace{0pt}Lower bound (pp)} & \textbf{\hspace{0pt}Upper bound (pp)} & \textbf{\hspace{0pt}Certifies increase?} \\
\midrule
None & $-$3 & +6 & No \\
A only & $-$3 & +6 & No \\
B only & $-$3 & +6 & No \\
A and B & +1 & +2 & Yes \\
\bottomrule
\end{tabular}
\end{table}

Given $L(N)>0$, we call $S$ a sufficient consistency set if $L(S)>0$, and seek a minimum-cardinality sufficient set:
\begin{equation}\label{eq:8}
{S}^{*}\in \mathop{\arg\min}_{S\subseteq N}|S|\;\text{s.t.}\;L(S)>0.
\end{equation}
Equivalently, for each counterexample labeling with $\Delta (x)\leq 0$, let $H(x)$ denote the groups whose labels differ between periods. Eliminating all counterexamples means finding a minimum hitting set intersecting every $H(x)$. In particular, any group satisfying $L(N\setminus \{i\})\leq 0$ is indispensable: by (5), no subset omitting i can certify an increase, so i belongs to every sufficient set. Our solver first fixes all indispensable groups, then runs branch-and-bound over the remaining groups, returning both a minimum sufficient set and a certificate that no smaller set exists.

How large a guaranteed gain can survive when a claim depends on many indispensable consistency conditions? Intuitively, removing any necessary condition from $S$ requires its incident edges to shift at least $\delta$ percentage points of later-period weight. Uniform labelings also claim at least $\delta$ points out of a fixed 100\% budget. As more conditions become necessary, the ceiling on the guaranteed gain shrinks.

\textbf{Proposition 4 (Trade-off between necessary conditions and guaranteed gain).} Under (1)--(2), let $L(S)=\delta >0$ (in percentage points). If $S$ contains $k\geq 1$ individually necessary conditions (removing any one yields a nonpositive lower bound), then
\begin{equation}\label{eq:9}
\delta \leq \frac{100}{\lceil k/2\rceil +1}.
\end{equation}
and for every positive integer $k$, a directed network attains equality.

\textbf{Proof sketch.} Removing any necessary group $i$ yields a nonpositive lower bound, so aligning $i$ in the later period must raise the later share by at least $\delta$ percentage points. That gain is bounded by $i$'s normalized outgoing or incoming weight. By the pigeonhole principle, at least $\lceil k/2\rceil$ necessary groups rely on the same direction, with pairwise disjoint edge sets. Meanwhile, the all-contract (or all-wallet) uniform labeling satisfies every constraint in $S$ and still claims at least $\delta$ percentage points from fixed-wallet senders (or into fixed-contract recipients), disjoint from those variable-group edges. Under a 100\% total weight budget, those $\lceil k/2\rceil$ groups share at most $100-\delta$ percentage points, yielding $\lceil k/2\rceil \delta \leq 100-\delta$ and hence (9). Appendix B.5 provides the full proof, positive-threshold extension, and tight construction for every $k$.

\subsection{Stability Under Sample Perturbations and Label-Verification Limits}\label{sec:3.6}

Equation (8) finds a minimum sufficient consistency set on one fixed sample. What if the sampled blocks shift slightly? We ask whether one fixed list of assumptions can match the full model's yes-or-no decision on the original sample and after omitting any single block. Formally, let $\mathcal{B}$ contain the original sample together with all leave-one-block-out samples. For each $s\in \mathcal{B}$, let ${L}_{s}(S)$ be the lower bound under $S$, and define the binary decision ${J}_{s}(S)=1\{{L}_{s}(S)>0\}$ (${J}_{s}(S)=1$ certifies a strict increase; ${J}_{s}(S)=0$ does not). We solve
\begin{equation}\label{eq:10}
{S}_{\mathcal{B}}^{*}\in \mathop{\arg\min}_{S\subseteq N}|S|\;\text{s.t.}\;{J}_{s}(S)={J}_{s}(N),\;\forall s\in \mathcal{B}.
\end{equation}

Since the original sample lies in $\mathcal{B}$, we have $|{S}_{\mathcal{B}}^{*}|\geq |{S}^{*}|$ whenever $L(N)>0$. Whenever full consistency already loses the guarantee on a perturbed sample, (5) ensures every subset agrees automatically. The minimum size increases only when every minimum sufficient set for the original sample fails to reproduce the full model's decision in at least one perturbed sample. Each positive leave-one-out sample defines a necessary subproblem whose optimal size lower-bounds (10). Verifying one fixed set of matching size across all samples confirms global optimality.

Alongside cross-period consistency, analysts may ask a second question: if specific group labels (wallet vs. contract) can be verified directly, which groups must a fixed-in-advance audit list cover? In Table 2, learning that A is a contract rules out A$\rightarrow$B as wallet-to-contract and settles the increase without checking B. Learning that A is a wallet leaves the outcome dependent on B. Stopping early on one realization does not guarantee stopping early in advance.

\textbf{Proposition 5 (Fixed verification lists).} A group is pivotal if two admissible labelings differing only in that group's label give opposite answers to the same decision question~\citep{r20}. Under independent group assignments and accurate verification, a fixed verification list guarantees a decision across all outcomes if and only if it covers every pivotal group~\citep{r33}.

The proof is direct. If any pivotal group is omitted, its witness pair agrees on the entire list but yields opposite answers. Conversely, if every pivotal group is covered, any two labelings matching on the list differ only on nonpivotal groups. Flipping nonpivotal groups one at a time never changes the decision, so both labelings give the same answer. Both A and B are pivotal in Table 2, so no fixed single-group list guarantees a decision. On any fixed ledger, HybridAudit computes attainable bounds, replayable extreme labelings, and pivotal lower bounds. Our accompanying optimization routines identify minimum consistency sets and verify their optimality.

\begin{takeawaybox}
This section shows how to test whether a network claim holds under uncertain node labels without checking every possible labeling. Within one period, a single pass over the network determines whether the two extreme labelings already cover the full range. Across two periods, we optimize directly over shared labelings and identify the fewest consistency assumptions needed to sustain a conclusion. Even two assumptions with no effect alone can jointly decide the outcome. Having established the framework on complete ledgers, Section 4 brings it to sampled Ethereum blocks where historical states can be missing and block sampling introduces uncertainty.
\end{takeawaybox}

\section{Data and Empirical Design}\label{sec:4}

The illustrative ledgers in Section 3 assumed complete observation and known account states. On a real blockchain, three empirical questions remain even when every admissible labeling supports a claim. Could missing historical account states overturn the conclusion? Which consistency conditions actually sustain it? And would the conclusion and its supporting conditions hold under a different sample of blocks? This section describes our block samples, state reconstruction, assumption-dependence experiments, statistical inference, and independent verification.

\subsection{Data Sources and Stratified Sampling}\label{sec:4.1}

We analyze three Ethereum mainnet block samples from our earlier study~\citep{r17} (Table 5). The earlier period spans May 2025 through September 2026, divided into six nearly equal block-height intervals with 49 blocks sampled per interval. The later period spans eight full UTC calendar weeks from October 5, 2026 to November 30, 2026 (excluding the endpoint), with 32 blocks sampled per week. Of the 598 blocks collected originally, 48 served for in-window validation~\citep{r17}. We use the remaining 550 blocks to compare activity shares across these two fixed observation windows, conducting cross-period bounding, assumption-dependence analysis, and sampling inference. Excluding previously used blocks and reserved intervals leaves 3,654,341 eligible blocks in the earlier period and 400,988 in the later period. Within each stratum, we sample blocks with equal probability without replacement using fixed seeds and retain every USDT, USDC, and DAI transfer meeting the criteria in Section 2.1 (Appendix A).

\begin{table}[htbp]
\centering
\caption{Ethereum mainnet samples and their analytical roles. Record counts are unweighted totals of eligible USDT, USDC, and DAI transfers. Endpoint states are verified at the time of each transfer.}\label{tab:5}
\scriptsize
\setlength{\tabcolsep}{3pt}
\renewcommand{\arraystretch}{1.15}
\begin{tabular}{@{}>{\raggedright\arraybackslash}p{0.18\textwidth}>{\raggedleft\arraybackslash}p{0.085\textwidth}>{\raggedleft\arraybackslash}p{0.11\textwidth}>{\raggedleft\arraybackslash}p{0.13\textwidth}>{\raggedleft\arraybackslash}p{0.14\textwidth}>{\raggedright\arraybackslash}p{0.24\textwidth}@{}}
\toprule
\textbf{\hspace{0pt}Sample} & \textbf{\hspace{0pt}Blocks} & \textbf{\hspace{0pt}Eligible records} & \textbf{\hspace{0pt}Both endpoints known} & \textbf{\hspace{0pt}Incomplete states} & \textbf{\hspace{0pt}Analytical role} \\
\midrule
Earlier formal sample & 294 & 42,543 & 42,442 & 101 & Earlier-period measurement \\
Later eight-week sample & 256 & 41,171 & 40,984 & 187 & Later-period measurement \\
\textbf{Cross-period total} & \textbf{550} & \textbf{83,714} & \textbf{83,426} & \textbf{288} & \textbf{Joint bounds and robustness} \\
Additional earlier sample & 48 & 8,145 & 8,124 & 21 & In-window validation only \\
\bottomrule
\end{tabular}
\end{table}

Blocks with lower inclusion probabilities represent more blocks. If stratum $h$ contains ${N}_{h}$ eligible blocks and yields ${n}_{h}$ sampled blocks, every selected block and its qualifying records carry the design weight ${w}_{h}={N}_{h}/{n}_{h}$. Given a labeling $x$, let ${y}_{b}(x)$ and ${d}_{b}$ denote block b's numerator and denominator contributions, and let ${s}_{h}$ be the blocks sampled in stratum $h$. The design-weighted share estimator is
\begin{equation}\label{eq:11}
\widehat{R}(x)=\frac{\sum_{h}{w}_{h}\sum_{b\in {s}_{h}}{y}_{b}(x)}{\sum_{h}{w}_{h}\sum_{b\in {s}_{h}}{d}_{b}}.
\end{equation}
Under log-level counting, ${d}_{b}$ counts eligible records in the block and ${y}_{b}(x)$ counts those meeting the target criterion. Under transaction-level counting, records are aggregated by transaction within each block following Section 2.1 before applying the same block weights. Sampled blocks with no qualifying transfers remain in their strata with zero contributions.

\subsection{Event-Time State Reconstruction and Missing States}\label{sec:4.2}

Missing account states affect different network metrics asymmetrically. In the later period, 80 transfers have an ordinary contract as recipient and an unknown sender, while 32 have an ordinary contract as sender and an unknown recipient. For wallet-to-contract counts, the first 80 depend on the sender's state, while the other 32 are excluded because the sender is already known to be a contract. For contract-involvement counts, all 112 records count unambiguously.

We anchor each transfer by block hash and log index, reconstructing account states from transaction order, contract creations, and delegation authorizations, and extracting the 20-byte delegation target for every hybrid account. Because EIP-7702 processes a transaction's authorization list before execution while later transactions can overwrite delegation~\citep{r06}, we resolve within-block changes in three steps. When no later authorization can modify delegation, we use the verified block-end state. When all relevant authorizations occur later, we use the previous block's end state. When an authorization occurs in or before the transfer and a later rewrite is possible, we check the pre-state of the next transaction. Endpoints with insufficient or conflicting evidence remain unknown.

We first isolate labeling effects on the 83,426 records whose endpoint states are both known (known-state records). We then restore the 101 earlier and 187 later incomplete records to their denominators while keeping all known endpoints fixed. On the full denominator, we evaluate two missing-state treatments. The first ties unknown appearances of the same address within a transaction to one label; the second allows each unknown endpoint to take either label record by record. Both treatments enforce identical labels on both endpoints of any self-transfer. Together, these three treatments (known-state, transaction-tied, and record-level unknown) distinguish labeling ambiguity from state-reconstruction gaps. Unknown states cluster among addresses created within the sampled block (Appendix A).

\subsection{Labeling Contrasts and Assumption-Dependence Experiments}\label{sec:4.3}

Combining two transfer directions (wallet-to-contract and contract-to-wallet), the four grouping rules in Table 3, and the three state treatments in Section 4.2 yields 24 fixed-sample cross-period problems. Within each state treatment, records, weights, and denominators stay fixed. For each problem, we compare three nested ranges: the uniform range, the joint shared-labeling range from (4), and the separate per-period range obtained by subtracting per-period extrema. The uniform range assigns all known-state hybrid accounts to wallets or all to contracts while treating unknown endpoints under the same rule. Denoting their widths in percentage points by ${W}_{\mathrm{uni}}$, ${W}_{\mathrm{joint}}$, and ${W}_{\mathrm{sep}}$, the gap ${W}_{\mathrm{joint}}-{W}_{\mathrm{uni}}$ measures feasible width missed by uniform checks, while ${W}_{\mathrm{sep}}-{W}_{\mathrm{joint}}$ measures extra slack introduced by separate subtraction.

Width differences alter qualitative conclusions only when they cross zero. We therefore track both directional mismatches. In the first, uniform checks agree on direction, but joint bounds touch or cross zero. In the second, separate bounds touch or cross zero, while joint bounds stay strictly on one side. To separate the mechanisms behind the first mismatch, we hold denominators fixed, exclude transfers between distinct variable hybrid groups from the numerator, and re-solve both bounds.

To test whether the constraint synergy modeled in Section 3.5 occurs on Ethereum, we take known-state, delegation-target wallet-to-contract transfers as our primary case. Across both periods, 40 recurring targets can affect that directional numerator, forming 780 unordered pairs. For each target, we compute its standalone gain from the empty set, ${g}_{i}(\emptyset )$, and its leave-one-out loss from the full set, ${g}_{i}(N\setminus \{i\})$. For every pair of distinct targets, we define their pairwise interaction relative to (7) as
\begin{equation}\label{eq:12}
{I}_{ij}={g}_{i}(\{j\})-{g}_{i}(\emptyset )=L(\{i,j\})-L(\{i\})-L(\{j\})+L(\emptyset ).
\end{equation}
Here ${I}_{ij}>0$ indicates synergy and ${I}_{ij}<0$ indicates overlap. We specifically flag pairs where a constraint with zero standalone effect turns positive once paired, and we check whether the local edge weights sustaining that interaction survive leave-one-block-out perturbations.

Under delegation-target grouping, we evaluate six configurations spanning two directional claims (rising wallet-to-contract share and falling contract-to-wallet share, negating the latter so both test strict positivity) across all three state treatments. For each configuration, we solve (8) to enumerate every minimum-cardinality sufficient consistency set on the original sample, distinguishing indispensable groups from the intersection shared by all tied minimum sets. We then hold each tied minimum set fixed across all 550 leave-one-block-out samples, rescaling surviving blocks in the affected stratum by ${n}_{h}/({n}_{h}-1)$. Finally, we solve (10) over all 551 scenarios in $\mathcal{B}$ to find a minimum fixed set preserving the full model's binary decision. These consistency lists constrain groups to retain one label across periods without specifying wallet versus contract; direct label-verification lists are evaluated separately under Proposition 5.

\subsection{Sampling Diagnostics, Conservative Inference, and Verification}\label{sec:4.4}

Recall the Section 2.1 example of two transactions contributing ten records and one record within the same block: sampling that block brings all 11 records in together, and omitting it excludes all 11. Even under log-level counting, the block remains the sampling unit. We run 12,000 stratified block resamples with replacement, recomputing denominators and re-solving exact shared-labeling bounds in each draw, alongside 550 leave-one-block-out runs to pinpoint high-influence blocks. Because the extremum-attaining labeling can switch across samples, conventional bootstrap quantiles need not guarantee valid coverage~\citep{r23}. We therefore pair block resampling and leave-one-block-out sensitivity diagnostics with conservative projection inference below. Standard block resampling and leave-one-block-out checks cover known-state and record-level unknown directional metrics, while the three USDT counts receive separate stratified resampling (Appendix C). Minimum-consistency perturbation checks cover all six delegation-target configurations, including transaction-tied unknown endpoints.

Generalizing sample conclusions to all eligible blocks requires estimating sampling error while recognizing that the labeling attaining an extremum may differ in another sample. Estimating variance only at the sample-optimal labeling ignores the risk that another labeling becomes extreme. We therefore apply first-order ratio linearization with finite-population correction under a fixed labeling~\citep{r21}. For address and delegation-target groupings, each block's minimum and maximum numerator weights bound how much its residual can vary across labelings. This yields an upper bound $\overline{\mathrm{SE}}$ on the sample linearized standard-error estimate (Appendix C.2--C.3). With exact sample bounds $\widehat{L}$ and $\widehat{U}$, the approximate conservative projection interval is
\begin{equation}\label{eq:13}
[\widehat{L}-z\;\overline{\mathrm{SE}},\;\widehat{U}+z\;\overline{\mathrm{SE}}].
\end{equation}
Uniform, record-endpoint, and monotone USDT metrics use linearized standard errors at their fixed extreme rules.

When testing many metrics simultaneously, the chance that at least one interval misses its population range grows. Formal population inference covers the 14 full-record intervals with record-level unknown endpoints (two directions times four groupings plus two periods times three USDT counts, or 28 one-sided limits). Applying the Bonferroni correction~\citep{r22} allocates a 5\% overall error allowance across all 28 one-sided limits, setting $z={\Phi }^{-1}(1-0.05/28)\approx 2.914$ for a nominal 95\% simultaneous coverage target. The minimum consistency sets and perturbation counts in Section 4.3 directly characterize fixed-sample assumption dependence.

We verify our criteria and solvers at three levels. First, three variable groups admit 12 possible directed arcs: six inter-group arcs, three from fixed wallets, and three into fixed contracts. Exhaustive enumeration over all ${2}^{12}=4,096$ binary graphs confirms Proposition 3 and our solver. Each period draws three unit-weight records with repetition from 14 arc types (the 12 variable arcs plus two constant-contribution types), yielding 560 distinct configurations per period; exhaustive enumeration over all ${560}^{2}=313,600$ ordered two-period pairs checks the Proposition 4 upper bound, and 24 explicit constructions for $k=1,\ldots,12$ verify equality attainment. Second, replaying every extreme labeling on the Ethereum ledger and running an independent mixed-integer solver confirms all 48 endpoints across the 24 fixed-sample problems. Third, independent integer routines verify all 780 target-pair interactions, all 3,306 scenario decisions across the six minimum-consistency configurations (6 $\times$ 551), and the optimality certificates for each of those six configurations.

Fixed-sample bounds and minimum consistency sets are evaluated using exact integer objectives. For stratified resampling and standard leave-one-block-out checks, changes within ${10}^{-8}$ percentage points of zero are treated as touching zero. All fixed-sample bounds, assumption-dependence optimizations, and sampling inferences operate on the frozen Ethereum mainnet samples from~\citet{r17}. Appendices A--C provide sampling frames, solver checks, and statistical details.

\begin{takeawaybox}
This section explains how we test Section 3's framework on real Ethereum data. Using 550 stratified blocks across two periods (83,714 stablecoin transfers), we reconstruct account states at transfer time and restore records with missing states to measure their full impact. We design experiments probing cross-period pitfalls, constraint interactions, and assumption stability, pairing block resampling, leave-one-block-out checks, and adjusted sampling intervals to separate labeling ambiguity, missing states, and sampling error. With data, design, and independent checks in place, Section 5 reports what actually happens on Ethereum.
\end{takeawaybox}

\section{Empirical Results}\label{sec:5}

Across our two Ethereum stablecoin samples, under the all-contract labeling the wallet-to-contract share rises by 2.66 percentage points, and under the all-wallet labeling it rises by 2.91 percentage points. Both uniform checks agree closely in direction and magnitude. Below we examine what those uniform checks miss, how cross-period consistency reshapes directional conclusions, which constraints interact in the real transfer graph, and whether the resulting claims survive sample perturbations and statistical inference.

\subsection{Uniform Agreement Masks a Trend Reversal}\label{sec:5.1}

Two uniform rules can report nearly identical totals while counting very different transfers. On the 40,984 later-period known-state transfers, all-contract labeling counts 3,886 wallet-to-contract records and all-wallet labeling counts 3,966, a net gap of just 80 records. That modest gap masks substantial record turnover: 1,076 hybrid-to-contract transfers enter the count while 996 wallet-to-hybrid transfers exit, totaling 2,072 swaps. Both uniform rules also omit 2,433 transfers between hybrid accounts (2,429 between distinct addresses). Allowing distinct addresses to take different labels admits part of that pool, subject to path constraints. Along a chain u$\rightarrow$v$\rightarrow$w of hybrid accounts, counting u$\rightarrow$v labels v a contract while counting v$\rightarrow$w labels v a wallet, so an address-consistent labeling counts at most one.

\begin{figure}[htbp]
\centering
\includegraphics[width=0.98\textwidth]{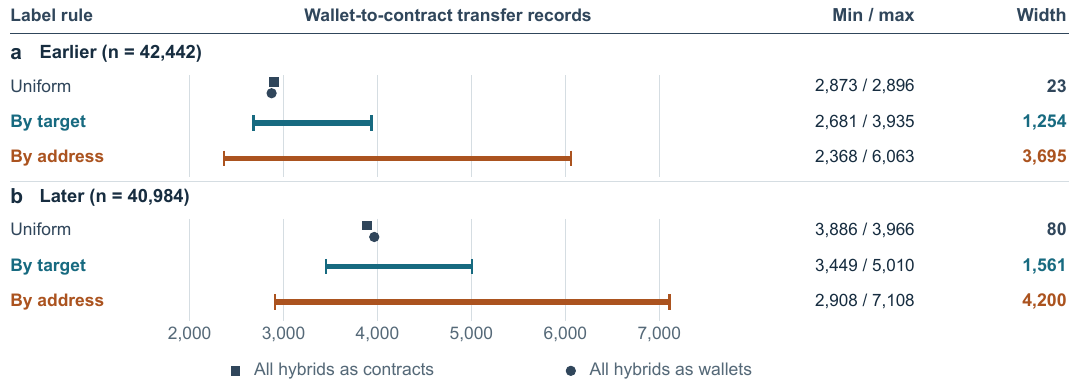}
\caption{\textbf{Transfer counts and attainable bounds across grouping rules.} (a) Earlier period. (b) Later period. Unweighted counts of known-state three-stablecoin transfers. Markers show the two uniform labelings, horizontal bars span attainable extrema under each grouping rule, and the right column reports range widths.}\label{fig:3}
\end{figure}

Relaxing uniform assignment widens both single-period counts and cross-period trends substantially. In Fig. 3(b), later-period address-based counts span 2,908 to 7,108 records (width 4,200), and delegation-target counts still span 1,561. Earlier, uniform checks differ by only 23 records, while address counts span 3,695. Applying block design weights (Section 4.1), uniform all-contract and all-wallet shares rise from 6.82\% to 9.48\% and from 6.77\% to 9.68\%. Allowing distinct hybrid addresses to take different labels while staying consistent across periods widens the attainable change to [$-$6.831, +11.496] percentage points. One witness labeling drops the share from 14.08\% to 7.25\% (Table 6).

\begin{table}[htbp]
\centering
\caption{Share decomposition for an address-based labeling attaining the cross-period lower bound. Each component sums the design weights of counted records divided by total known-state weight in that period; changes are computed before rounding.}\label{tab:6}
\footnotesize
\setlength{\tabcolsep}{6pt}
\renewcommand{\arraystretch}{1.15}
\begin{tabular}{@{}>{\raggedright\arraybackslash}p{0.44\textwidth}rrr@{}}
\toprule
\textbf{\hspace{0pt}Counted transfer type} & \textbf{\hspace{0pt}Earlier share} & \textbf{\hspace{0pt}Later share} & \textbf{\hspace{0pt}Change (pp)} \\
\midrule
Ordinary wallet $\rightarrow$ ordinary contract & 5.56\% & 7.05\% & +1.50 \\
Ordinary wallet $\rightarrow$ hybrid account & 1.23\% & 0.04\% & $-$1.19 \\
Hybrid account $\rightarrow$ ordinary contract & 1.08\% & 0.04\% & $-$1.05 \\
Hybrid account $\rightarrow$ hybrid account & 6.21\% & 0.12\% & $-$6.09 \\
\textbf{Total} & \textbf{14.08\%} & \textbf{7.25\%} & \textbf{$-$6.83} \\
\bottomrule
\end{tabular}
\end{table}

Table 6 shows how this reversal arises. Fixed ordinary wallet-to-contract transfers rise by 1.50 percentage points. By contrast, hybrid-to-hybrid transfers omitted by both uniform checks contribute 2,631 counted logs earlier but only 50 of 2,433 later, pulling the change down by 6.09 percentage points and outweighing the fixed gain. To separate inter-hybrid links from offsetting shifts across addresses, we keep denominators fixed, exclude transfers between distinct hybrid addresses from the numerator, and re-solve. The omitted width ${W}_{\mathrm{joint}}-{W}_{\mathrm{uni}}$ falls from 18.078 to 6.831 percentage points (down 62.2\%), but the re-solved lower bound remains negative at $-$0.755 percentage points. Inter-hybrid edges drive most of the omitted width, while offsetting shifts across addresses alone already reverse the trend. Only 97 of 5,189 earlier and 5,821 later hybrid addresses recur across periods, so most addresses remain unconstrained over time. Address-level consistency therefore cannot establish the rise.

\subsection{Separate Per-Period Bounds Mask Certified Directions}\label{sec:5.2}

Computing exact bounds separately in each period and subtracting them creates the opposite error by pairing extremes that cannot occur together. Under delegation-target grouping on known-state records, the wallet-to-contract share spans 6.314\%--9.273\% earlier and 8.415\%--12.224\% later. Subtracting those bounds gives [$-$0.858, +5.910] percentage points and leaves the direction undetermined. Enforcing shared labels across periods tightens the attainable range to [+0.157, +4.961] percentage points (8.324\% to 8.481\% at the lower-bound witness), which confirms a sample increase. The apparent $-$0.858 percentage-point drop requires contradictory labels across periods and cannot occur under any shared labeling. As Table 7 shows, the reverse direction exhibits the same pattern: separate subtraction spans [$-$14.199, +3.640] percentage points, while shared labeling tightens the range to [$-$9.992, $-$0.293] percentage points and confirms a sample decrease.

\begin{table}[htbp]
\centering
\caption{Cross-period share-change ranges across three checks (percentage points). Pooled three-stablecoin known-state transfers with block design weights (later minus earlier). Bold ranges mark conclusions established by joint optimization but left indeterminate by separate per-period bounds.}\label{tab:7}
\scriptsize
\setlength{\tabcolsep}{3pt}
\renewcommand{\arraystretch}{1.15}
\begin{tabular}{@{}>{\raggedright\arraybackslash}p{0.18\textwidth}>{\raggedright\arraybackslash}p{0.18\textwidth}>{\centering\arraybackslash}p{0.17\textwidth}>{\centering\arraybackslash}p{0.19\textwidth}>{\centering\arraybackslash}p{0.19\textwidth}@{}}
\toprule
\textbf{\hspace{0pt}Grouping rule} & \textbf{\hspace{0pt}Direction} & \textbf{\hspace{0pt}Uniform labelings} & \textbf{\hspace{0pt}Joint shared labeling} & \textbf{\hspace{0pt}Separate per-period} \\
\midrule
By address & Wallet $\rightarrow$ contract & [+2.660, +2.909] & [$-$6.831, +11.496] & [$-$7.199, +11.766] \\
By address & Contract $\rightarrow$ wallet & [$-$7.433, $-$4.355] & [$-$15.908, +6.176] & [$-$16.288, +6.531] \\
By delegation target & Wallet $\rightarrow$ contract & [+2.660, +2.909] & \textbf{[+0.157, +4.961]} & [$-$0.858, +5.910] \\
By delegation target & Contract $\rightarrow$ wallet & [$-$7.433, $-$4.355] & \textbf{[$-$9.992, $-$0.293]} & [$-$14.199, +3.640] \\
\bottomrule
\end{tabular}
\end{table}

Why does cross-period consistency settle the direction under target grouping but barely narrow address bounds? Raw overlap count alone cannot predict bound tightening. Across periods, 97 hybrid addresses recur (67 active for wallet-to-contract flows), touching only 5.14\% of weighted records on average (4.44\% earlier, 5.85\% later). Shared address labels thus tighten the two directional ranges by just 0.639 and 0.735 percentage points. By contrast, only 46 delegation targets recur (40 active), fewer than half as many groups, but they cover 15.94\% of weighted records (12.64\% earlier, 19.24\% later). That concentration shrinks the two ranges by 1.963 and 8.141 percentage points and establishes both directions. Even with identical recurring targets and the same 15.94\% coverage, tightening differs more than fourfold across directions (8.141 versus 1.963 percentage points). Shared flow weight bounds potential impact, while transfer direction and cross-period label conflicts determine how much tightening materializes. Across all 24 fixed-sample problems, 12 shift from uniform agreement to joint indeterminacy, 9 shift from separate-bound indeterminacy to joint certification, and 3 keep unchanged outcomes.

\textbf{Computational feasibility on observed networks.} Although general directed Max-Cut is NP-hard, variable elimination yields exact bounds in 78.0 ms and 28.6 ms on the two primary Ethereum instances. On known-state wallet-to-contract records, address grouping retains 7,505 active variables from 10,913 addresses (4,883 adjacencies). Those variables split into 2,670 disconnected components, so each elimination step tracks at most 3 simultaneous neighbors (induced width 3, at most 8 table rows). Computing both bounds and recovering labelings takes 78.0 ms (33.6 MiB). Target grouping merges many addresses into 156 shared programs (from 202 targets; 149 adjacencies, 94 components). Local dependencies become denser, so a step tracks up to 9 neighbors (512 rows), but the smaller graph still finishes in 28.6 ms (24.1 MiB). Across all 24 problems, variable elimination matches independent mixed-integer programming on all 48 endpoints, with median runtimes of 57.7 ms versus 400.7 ms (Appendix C.1).

\subsection{Individually Inert Conditions Jointly Decide the Verdict}\label{sec:5.3}

Not all 40 active delegation targets carry equal weight, and one indispensable target leaves both bounds unchanged when constrained alone. Comparing standalone additions against leave-one-out removals identifies three indispensable targets whose individual removal breaks the positive lower bound. Target $Q$ (prefix \texttt{0xc43b6c6a}) shows the sharpest contrast. Constrained alone while all other targets vary freely, $Q$ leaves both bounds unchanged (${g}_{Q}(\emptyset )=0$). When the other 39 targets stay consistent, however, releasing $Q$ drops the lower bound by 0.241 percentage points, from +0.157 to $-$0.083 percentage points. Scanning all 780 unordered pairs via (12) finds 9 positive synergies, 13 overlaps, and 758 zero interactions. Exactly one partner activates $Q$ from zero: target $P$ (prefix \texttt{0x45b98e8c}). Constraining $P$ alone yields $-$0.845 percentage points, and adding $Q$ lifts it by 0.224 percentage points to $-$0.621.

The directed flow between $P$ and $Q$ makes this synergy transparent. Among edges able to shift wallet-to-contract counts, all active outgoing edges from $P$ go to $Q$, and all active incoming edges to $Q$ come from $P$. These $P\to Q$ transfers span 107 records across 9 blocks earlier (0.253\% weighted share) and 206 across 48 blocks later (0.503\%), far exceeding $Q$'s own active outgoing edges (0.031\% and 0.100\%). Minimizing the later-minus-earlier change favors counting $P\to Q$ in the earlier period and excluding it from the later period. While $P$ may take different labels across periods, keeping $Q$ a contract throughout still achieves that split (with $P$ wallet earlier, contract later), so constraining $Q$ alone leaves both bounds unchanged. Once $P$ must stay consistent across periods, the only remaining way to split $P\to Q$ is to assign $Q$ as contract earlier and wallet later. Requiring consistency on $Q$ then eliminates that channel.

Holding the other 39 targets consistent and re-optimizing all remaining labels across all four (earlier, later) choices for $Q$ confirms this mechanism directly. Fixing $Q$ at (contract, contract), (wallet, contract), or (wallet, wallet) keeps the minimum change positive (+0.157, +0.157, and +0.169 percentage points). Only switching $Q$ from contract to wallet drops the bound below zero ($-$0.083 percentage points). Requiring $Q$ to keep one label across periods rules out that switch and restores +0.157 percentage points. Activating a constraint depends on its partner, while flipping the global conclusion also depends on how close the remaining network pushes the bound to zero. Even a single zero-to-positive synergistic pair can determine whether a network-wide claim holds.

\subsection{Minimum Consistency Sets Under Sample Perturbations}\label{sec:5.4}

Finding the smallest set of assumptions that suffices on one sample often leaves very little safety margin. Constraining only the three indispensable targets still leaves the lower bound negative at $-$0.432 percentage points. Solving (8) shows that at least 10 targets must stay consistent to certify an increase on the original sample. Exactly three minimum sets of size 10 exist among the 40 active targets, sharing 8 targets (the 3 indispensable ones plus 5 replaceable only in larger sets). Although all three minimum sets agree qualitatively with the full 40-target model, their safety margins differ substantially. The full model preserves a +0.157 percentage-point margin, while all three 10-target sets keep margins below 0.013 percentage points (+0.0082, +0.0083, and +0.0129).

Omitting a single block shows how quickly that thin margin disappears. Later-period block 26,204,421 holds 326 known-state records, including 62 ordinary wallet-to-contract transfers. Dropping that block and reweighting its week lowers all four bounds by roughly 0.092 percentage points. The full model survives at +0.065 percentage points, while all three 10-target sets fall below zero (about $-$0.084, $-$0.084, and $-$0.080). This impact comes mainly from records with unambiguous labels: the fixed wallet-to-contract component alone falls from 7.051\% to 6.952\% ($-$0.099 percentage points), exceeding the drop in all four bounds. Because all four models experience nearly the same shift, their diverging conclusions stem directly from their original safety margins.

Repeating this check across all 550 block omissions shows that this fragility is systematic. The full 40-target model guarantees an increase in 549 runs. The three 10-target sets fail to do so in 123, 123, and 91 runs, disagreeing with the full model in 122, 122, and 90 runs, respectively. In \textbf{90 omissions, all three minimum sets fail together while the full model still confirms a rise}. Swapping to another minimum-size list therefore cannot preserve every decision. Solving (10) over all 551 scenarios (original sample plus 550 omissions) shows that one fixed list needs at least \textbf{14 targets} to match the full model everywhere. Omitting block 26,204,421 alone proves no 13-target set suffices, and one fixed 14-target set matches all 551 outcomes, including the single omission where full consistency fails. Table 8 reports all six delegation-target configurations. In every case, stability under block perturbations requires far more conditions than the original sample alone. Restoring incomplete states widens the gap further, reaching 17 versus 31 under record-level unknown wallet-to-contract transfers.

\begin{table}[htbp]
\centering
\caption{Minimum consistency sets and leave-one-block-out stability across six delegation-target configurations. Active gives active recurring targets; Core the indispensable core; Original min. the minimum sufficient set size on the original sample; Ties the number of tied original minimum sets; Failures the block omissions (out of 550) where the full model still certifies the direction while every original minimum set fails; and Robust min. the smallest fixed set surviving all 551 scenarios.}\label{tab:8}
\scriptsize
\setlength{\tabcolsep}{2.5pt}
\renewcommand{\arraystretch}{1.15}
\begin{tabular}{@{}>{\raggedright\arraybackslash}p{0.195\textwidth}>{\raggedright\arraybackslash}p{0.145\textwidth}>{\raggedleft\arraybackslash}p{0.085\textwidth}>{\raggedleft\arraybackslash}p{0.065\textwidth}>{\raggedleft\arraybackslash}p{0.125\textwidth}>{\raggedleft\arraybackslash}p{0.065\textwidth}>{\raggedleft\arraybackslash}p{0.105\textwidth}>{\raggedleft\arraybackslash}p{0.115\textwidth}@{}}
\toprule
\textbf{\hspace{0pt}Directional claim} & \textbf{\hspace{0pt}State treatment} & \textbf{\hspace{0pt}Active} & \textbf{\hspace{0pt}Core} & \textbf{\hspace{0pt}Original min.} & \textbf{\hspace{0pt}Ties} & \textbf{\hspace{0pt}Failures} & \textbf{\hspace{0pt}Robust min.} \\
\midrule
Wallet $\rightarrow$ contract rise & Known-state & 40 & 3 & 10 & 3 & 90 & \textbf{14} \\
Wallet $\rightarrow$ contract rise & Transaction-tied & 40 & 6 & 14 & 1 & 202 & \textbf{29} \\
Wallet $\rightarrow$ contract rise & Record-level & 40 & 8 & 17 & 15 & 196 & \textbf{31} \\
Contract $\rightarrow$ wallet drop & Known-state & 39 & 3 & 5 & 3 & 8 & \textbf{13} \\
Contract $\rightarrow$ wallet drop & Transaction-tied & 39 & 3 & 6 & 1 & 224 & \textbf{19} \\
Contract $\rightarrow$ wallet drop & Record-level & 39 & 5 & 8 & 1 & 182 & \textbf{23} \\
\bottomrule
\end{tabular}
\end{table}

\subsection{Population Inference and Downstream Reporting Impact}\label{sec:5.5}

Even when every admissible labeling agrees on the sample, block-sampling noise can leave the population trend undetermined. On delegation-target wallet-to-contract flows, restoring the 101 earlier and 187 later incomplete records keeps sample lower bounds positive (+0.064 percentage points under transaction-tied unknowns; +0.044 under record-level unknowns). Applying conservative projection inference and Bonferroni adjustment (Section 4.4), however, widens the interval to [$-$4.047, +9.226] percentage points (Fig. 4(a)). Later-period block 26,381,653 explains why: it holds 630 eligible transfers, including 456 fixed ordinary wallet-to-contract logs invariant to hybrid labels. Omitting that single block drops the full-record lower bound from +0.044 to $-$0.960 percentage points (and the known-state bound from +0.157 to $-$0.851). The local synergy between $P$ and $Q$ from Section 5.3 still holds, but the network-wide increase guarantee disappears. Under full-record bounds, 19 of 550 block omissions and 6,626 of 12,000 resamples touch or cross zero, and 11 omissions break the contract-to-wallet decrease guarantee (Appendix C.4). Resolving node labels shrinks labeling ambiguity but cannot offset block-sampling variance.

\begin{figure}[htbp]
\centering
\includegraphics[width=0.98\textwidth]{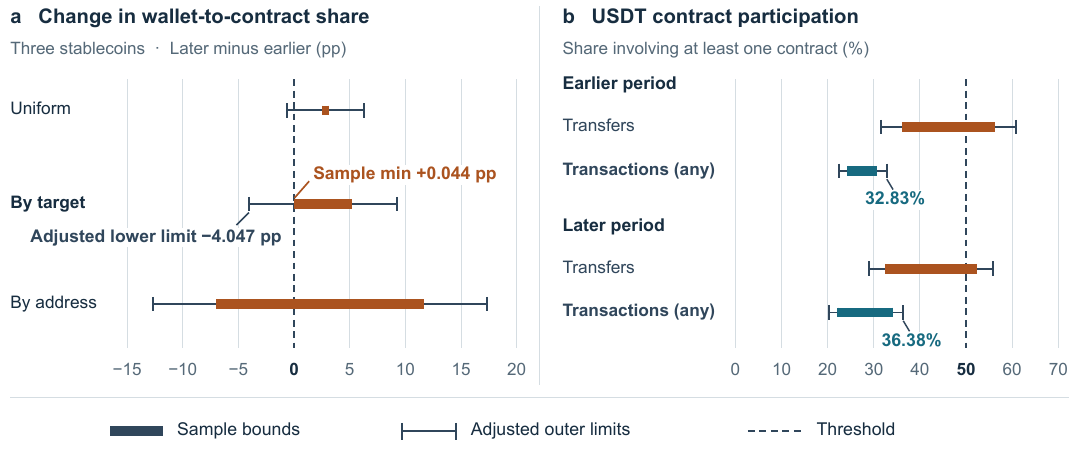}
\caption{\textbf{Sample bounds and adjusted outer limits for two network claims.} (a) Change in pooled wallet-to-contract share (percentage points). (b) USDT contract-involvement shares. Both panels include all eligible records with record-level unknown endpoints. Thick bars span sample extrema, thin bars show Bonferroni-adjusted outer limits, and dashed lines mark 0 and 50\%.}\label{fig:4}
\end{figure}

The second claim, whether most USDT activity involves smart contracts, shows a different pattern: counting whole transactions settles the answer even under worst-case labeling and adjusted sampling inference. The earlier sample holds 24,228 eligible USDT logs across 13,988 transactions, and the later holds 21,247 logs across 15,197 transactions. Log-level contract-involvement shares span 36.37\%--56.04\% earlier and 32.56\%--52.19\% later, crossing 50\% in both periods. Counting each transaction once if any USDT log touches a contract caps sample shares at 30.52\% and 33.92\%, even when every hybrid account and unknown endpoint is assigned to contracts. After sampling inference and Bonferroni adjustment, upper limits remain well below half at \textbf{32.83\% and 36.38\%} (Fig. 4(b); transaction-balanced sample bounds stay at 30.37\% and 33.85\%). Both transaction size and intra-transaction composition explain this gap. At the upper-bound labeling, contract-involved USDT transactions average 3.31 weighted logs earlier (2.16 later) versus 1.04 (1.01) for other transactions. Thus the 30.52\% of earlier transactions touching a contract carry \textbf{58.41\%} of all USDT logs, and \textbf{95.94\%} of those logs involve a contract (58.41\% $\times$ 95.94\% $\approx$ 56.04\%).

Downstream reporting exposure depends on which fields a query reads and how heavily affected records weigh in the metric. In fixed-input reconstructions from~\citep{r17}, Dune monthly query 9137537 has no delegated recipients among its candidates, leaving its selected records unchanged. In hourly PYUSD query 9131263, by contrast, excluding just 2 of 210 addresses reduces gross inflow by \textbf{62.74\%} (from 450,423.03 to 167,817.71 PYUSD) because those two addresses receive most of the flow. Appendix D details reconstruction criteria and summaries for Dune and Artemis.

\begin{takeawaybox}
On real Ethereum transfers, the same ledger yields very different robustness outcomes across claims. For the reported rise in wallet-to-contract transfers, uniform extremes hide a consistent address-level drop from 14.08\% to 7.25\%. Grouping by delegation target confirms a sample rise, but its minimum sustaining assumptions expand from 10 to 14 under single-block omissions, and sampling error leaves the population trend undetermined. By contrast, fewer than half of USDT-bearing transactions involve contracts across every labeling, missing-state, and sampling check. Section 6 generalizes these findings into measurement principles and practical audit guidelines for directed networks.
\end{takeawaybox}

\section{Discussion}\label{sec:6}

Even when every observable node state is verified, network conclusions still depend on how categories are defined and whether labels stay fixed across periods. Uncertain node labels do not automatically mean an uncertain claim: the same ambiguous nodes can overturn one claim while leaving another intact. Below we summarize our findings as three measurement principles, an audit triage guide, and cross-network guidance.

\subsection{Design Principles for Robust Network Measurement}\label{sec:6.1}

\textbf{Principle 1: Disagreement between admissible labelings disproves robustness; agreement requires checking whether any admissible labeling can overturn the claim.} Placing uncertain nodes into one group and then the other~\citep{r26,r27} carries asymmetric evidential weight. Disagreement immediately yields a counterexample, while agreement still leaves room for mixed labelings to reverse the conclusion. For threshold claims, showing that all admissible outcomes stay on one side of the cutoff settles robustness without computing both exact extrema. When exact bounds are needed, Propositions 1 and 3 certify them for monotone measures and directed cuts. Across periods, bounds must avoid both traps: cover every admissible labeling so reversals are not missed (Section 5.1), but exclude contradictory cross-period switches so valid directional findings are not discarded (Section 5.2).

\textbf{Principle 2: Standalone gain from adding a condition does not capture indispensability.} Why does one-at-a-time checking work for single-period cuts but fail for cross-period consistency conditions? For a nonnegative directed cut, starting from the higher uniform labeling, submodularity guarantees that no combination of group changes can raise the count if no individual change does (Proposition 3). Cross-period consistency constraints can instead interact synergistically. In Section 5.3, constraining target $Q$ alone left both bounds unchanged, but removing it from the full set overturned the network conclusion. Adding constraints from the empty set tests standalone improvement, while removing them from the full set tests whether the conclusion holds without them. Ranking assumptions solely by standalone gain can therefore discard conditions necessary to sustain the claim.

\textbf{Principle 3: Minimum sufficiency does not guarantee stability under sample perturbations.} Prior work on breakdown frontiers studies assumption boundaries and their statistical inference~\citep{r32}. Here we examine minimum discrete consistency sets and whether one fixed set preserves the full model's decision under sample perturbations. In Section 5.4, all three 10-target sets held margins near zero (below 0.013 percentage points) and failed simultaneously in 90 single-block omissions where the full model held. Beyond the thin empirical margins and influential blocks in this sample, Proposition 4 formalizes a general structural ceiling under finite network weight across all directed networks. If removing any necessary condition breaks positivity, each must account for enough weight to shift the outcome, while disjoint groups in one direction share a fixed 100\% weight budget. Necessary condition counts and guaranteed margins therefore cannot grow large together, and the underlying single-group capacity bounds in Appendix B.5 also drive branch-and-bound pruning in Appendix C.1. Studies reporting minimum sufficient sets should pair them with worst-case margins and fixed-set perturbation checks.

\subsection{Audit Triage and Label-Verification Limits}\label{sec:6.2}

On the same USDT transfers and ambiguous accounts, why does transaction counting settle the majority question while record counting leaves it open? One criterion decides whether verification can stop: \textbf{whether remaining uncertainty can push the metric across the decision threshold}. For transactions, even worst-case labeling plus adjusted sampling inference stays below 50\%, so extra label checks narrow the interval without changing the conclusion. For records, the two uniform labelings already sit on opposite sides of 50\%, and switching to transactions answers a different question. Table 9 pairs all four diagnostic states with defensible wording and next steps. As block 26,381,653 in Section 5.5 shows, when influential blocks drive variance, auditing more hybrid accounts cannot resolve sampling uncertainty. Effort should shift to influential blocks and stratum coverage, or to historical state recovery whenever missing states tip the bound.

\begin{table}[htbp]
\centering
\caption{Audit triage for network measurement claims and recommended next steps. Each row links a specific claim's evidential status to its defensible wording and next verification action.}\label{tab:9}
\footnotesize
\setlength{\tabcolsep}{4pt}
\renewcommand{\arraystretch}{1.15}
\begin{tabular}{@{}>{\raggedright\arraybackslash}p{0.16\textwidth}>{\raggedright\arraybackslash}p{0.27\textwidth}>{\raggedright\arraybackslash}p{0.24\textwidth}>{\raggedright\arraybackslash}p{0.25\textwidth}@{}}
\toprule
\textbf{\hspace{0pt}Status} & \textbf{\hspace{0pt}Defensible statement} & \textbf{\hspace{0pt}Basis} & \textbf{\hspace{0pt}Next step} \\
\midrule
Robust to labeling and sampling & Fewer than half of USDT-bearing transactions involve contracts in both periods & Adjusted upper limits stay below 50\% across labeling, missing states, and sampling & State unit and windows; stop label verification for this claim \\
Label-dependent & Whether most USDT transfer records involve contracts depends on hybrid-account labels & Admissible labelings move the share across the 50\% threshold & Verify pivotal labels or report both bounds \\
Consistency-dependent & Sustaining the verified wallet-to-contract rise grows from 10 to 14 targets under block perturbations & Original minimum sets fail to preserve all leave-one-block-out verdicts & Justify consistency assumptions, report safety margins, and test perturbation stability \\
Sampling-inconclusive & Under delegation-target consistency, the sample wallet-to-contract share is higher in the later period & Sample lower bound stays positive, but sampling-adjusted limits cross zero & Report as a sample finding; inspect influential blocks and stratum coverage \\
\bottomrule
\end{tabular}
\end{table}

When a claim is label-dependent, auditing the ten highest-weight targets in advance still cannot guarantee a decision, and its decision power differs substantially across directions. Returning to the second row of Table 9 on known-state USDT records with block weights, we rank delegation targets solely by the weight of records whose inclusion remains mutable. We pick the top ten per period and assume each verified target reveals its group's label. Suppose all ten turn out to be contracts. Earlier, the share reaches at least 53.43\% and confirms a majority; later, it spans 49.68\%--52.00\%, straddling 50\% despite a width under three percentage points. Enumerating all 1,024 binary outcome combinations shows strong directional asymmetry. Earlier, 179 combinations confirm a majority, 671 rule it out, and 174 stay open. Later, \textbf{972 combinations rule out a majority, 52 stay open, and 0 confirm a majority} (frequency ranking gives identical counts; Appendix D).

No alternative fixed list of ten targets can close this gap. In each period, we identified at least 11 pivotal delegation targets whose label alone can move the USDT record share across 50\%. By Proposition 5, any fixed verification list that guarantees a decision must contain \textbf{at least 11 targets} per period. Because additional pivotal groups may exist, 11 is a proven lower bound rather than an exact minimum. This separates three distinct quantities. Section 5.4's \textbf{10} and \textbf{14} are exact minimum sizes of cross-period consistency sets (on the original sample and across all 551 scenarios, including the single omission where full consistency fails) that require no wallet-versus-contract labels. By contrast, \textbf{at least 11} is a lower bound on direct label verification for single-period USDT records.

\subsection{Extending Beyond Ethereum and Scope Conditions}\label{sec:6.3}

Applying this framework beyond Ethereum requires three choices: which links qualify, which nodes share a label, and what substantive grounds justify cross-period consistency. Returning to the multi-campus university example in Section 1, grouping by headquarters fixes one regional label while headquarters stay unchanged. Grouping by research site instead lets collaborations from the same university fall in different regions. Each choice answers a distinct question and defines a distinct admissible labeling space. For two-group undirected collaboration networks, replace each undirected edge with two opposite directed arcs of equal weight. Whenever two endpoints lie in different groups, \textbf{exactly one} arc points from group 1 to group 2. Dividing the directed cut numerator in (1) by the original undirected total weight therefore gives the exact undirected cross-group share, enabling Propositions 2 and 3 and exact cross-period variable elimination. Similarly, in financial networks with mixed personal-and-business accounts, grouping must match whether analysis targets accounts, owners, or transactions. In every domain, tightening a bound never justifies imposing a constraint; minimum sufficient sets identify the exact assumptions sustaining a claim for domain scrutiny.

Proposition 3 and our cross-period optimization apply to ratios with fixed positive denominators, fixed nonnegative weights, and independently assignable binary groups. Some metrics alter the denominator when labels change, such as the Artemis wallet-only filter in Appendix D, or enforce fixed group-size quotas. There, individual rules can still be compared directly, while the fixed-denominator criterion does not apply. On-chain records establish code and delegation status, while domain context determines economic roles; because HybridAudit exports replayable extreme labelings, analysts can inspect witness structures directly against domain context. Several natural extensions follow. Future work can integrate minimum-set routines into HybridAudit, extend Proposition 5 to adaptive audits under heterogeneous costs, and test the framework on social, collaboration, and multi-chain networks.

\section{Conclusion}\label{sec:7}

When some node labels are uncertain, agreement between two extreme labelings does not establish that a network claim is robust. Whether those two extremes determine the full measurement range depends on how the metric uses node labels and which labelings remain admissible together.

With a fixed positive denominator, fixed nonnegative weights, and independently assignable groups, maximizing a directional cross-group share is NP-hard in general, but testing whether uniform labelings attain both single-period bounds takes linear time. Cross-period comparisons face two opposite risks. Checking only uniform labelings can miss feasible reversals, while subtracting separate per-period extrema can admit changes that no cross-period consistent labeling allows. Optimizing directly under the specified cross-period consistency constraints identifies both pitfalls.

Unlike single-period checks, cross-period consistency conditions can interact synergistically. Two conditions that leave both measurement bounds unchanged in isolation can jointly determine the network-wide direction of change. We derive an attainable upper bound linking the number of necessary conditions to the guaranteed gain. Our empirical analysis further shows that minimum assumptions sufficient for one observed sample need not preserve the conclusion when observations shift.

Returning to our motivating Ethereum stablecoin report, both uniform labelings indicate a rising wallet-to-contract share, but one consistent address labeling reduces that share from 14.08\% to 7.25\%. Under delegation-target grouping, establishing an increase on the known-state original sample requires at least 10 of 40 active recurring targets to keep consistent labels. Preserving the full model's decision across the original sample and every single-block omission with one fixed set requires at least 14 targets. Even under full consistency, sampling uncertainty leaves the population trend undetermined.

For the USDT majority claim, robustness depends on the counting unit. Counting individual records leaves the answer label-dependent. Counting whole transactions confirms fewer than half in both periods, with adjusted upper limits of 32.83\% and 36.38\% after accounting for labeling ambiguity, missing states, and block sampling.

Uncertainty in node labels need not imply uncertainty in network conclusions. Even when individual labels remain unresolved, researchers can establish which claims survive relabeling, which assumptions sustain them, and whether those assumptions remain sufficient as observations change.

\phantomsection
\addcontentsline{toc}{section}{Declarations}
\section*{Declarations}

\begin{itemize}
\item \textbf{Funding:} No funding was received for conducting this study.
\item \textbf{Conflict of interest / Competing interests:} The authors have no competing interests to declare that are relevant to the content of this article.
\item \textbf{Ethics approval and consent to participate:} Not applicable. This study analyzes publicly accessible blockchain records and published aggregate statistics without human participants or private personal data.
\item \textbf{Consent for publication:} Not applicable.
\item \textbf{Data and code availability:} The source code, tests, documentation, and synthetic example generator for \texttt{HybridAudit} 1.1.0.dev0 are publicly available at \url{https://github.com/dcszhang/hybrid-account-audit}. The underlying Ethereum transaction records are publicly accessible through archival blockchain data services. The sampling design, account-state reconstruction criteria, and aggregate results are documented in this article and its appendices. The derived account-state ledgers and study-specific optimization scripts are maintained separately and are not publicly distributed.
\item \textbf{Author contributions:} Zhang Sheng and Benrui Chen conceived the study, developed the methodology and mathematical proofs, implemented \texttt{HybridAudit}, conducted the empirical analysis, and drafted the manuscript. Shengrong Zhu and Yiran Huang assisted with data collection, verification checks, and figure preparation. Shengchen Duan, Shen Wang, and Bin Fu contributed to methodological validation, critical review, and supervision. All authors read and approved the final manuscript.
\end{itemize}

\clearpage
\appendix
\counterwithin{table}{section}
\renewcommand{\thetable}{\thesection\arabic{table}}
\renewcommand{\theHtable}{appendix.\thesection.\arabic{table}}
\renewcommand{\thesection}{\Alph{section}}

\section{Sampling Frames and Missing Historical States}\label{app:A}

\subsection{Sampling Frames and Stratified Selection}\label{app:A.1}

\begin{table}[htbp]
\centering
\caption{Sampling frames and uses of the samples. Both ends of each block height range are inclusive. Before each draw, we excluded previously used blocks and the adjacent heights or intervals set aside under the protocol for that sample. The first and second rows cover the same period, so their eligible block counts should not be added.}\label{tab:A1}
\scriptsize
\setlength{\tabcolsep}{2.5pt}
\renewcommand{\arraystretch}{1.15}
\begin{tabular}{@{}>{\raggedright\arraybackslash}p{0.15\textwidth}>{\raggedright\arraybackslash}p{0.21\textwidth}>{\raggedleft\arraybackslash}p{0.12\textwidth}>{\raggedleft\arraybackslash}p{0.11\textwidth}>{\raggedright\arraybackslash}p{0.15\textwidth}>{\raggedright\arraybackslash}p{0.15\textwidth}@{}}
\toprule
\textbf{\hspace{0pt}Sample} & \textbf{\hspace{0pt}Ethereum mainnet block heights} & \textbf{\hspace{0pt}Excluded before sampling} & \textbf{\hspace{0pt}Eligible} & \textbf{\hspace{0pt}Stratified draw} & \textbf{\hspace{0pt}Blocks used for cross-period bounds} \\
\midrule
Earlier formal sample & 22,431,084--26,093,737 & 8,313 & 3,654,341 & 6 strata, 49 blocks each & 294 blocks \\
Additional earlier sample & 22,431,084--26,093,737 & 239,035 & 3,423,619 & 6 strata, 8 blocks each & Excluded \\
Later period & 26,122,440--26,524,358 & 931 & 400,988 & 8 weeks, 32 blocks each & 256 blocks \\
\bottomrule
\end{tabular}
\end{table}

The earlier formal sample first divides the full block-height span into six nearly equal intervals and then excludes pilot, development, and buffer heights within each interval before sampling. The 48 additional earlier blocks served earlier verification and are excluded from cross-period bounds here~\citep{r17}. The later period spans eight consecutive UTC weeks from 2026-10-05 00:00 to 2026-11-30 00:00 (excluding the right endpoint), with each week forming one stratum. Within each stratum, deterministic SHA-256 rejection sampling from fixed seeds maps digests to heights without modulo bias, skipping excluded or duplicate blocks. Every sampled block includes all positive-value, nonzero-endpoint, well-formed ERC-20 transfer logs (retaining self-transfers) for USDT, USDC, and DAI, uniquely keyed by block hash and log index.

The earlier study~\citep{r17} fixed its out-of-time validation protocol locally on December 8, 2026, after the observation window had closed but before examining the validation metrics. The labeling bounds, constraint interactions, minimum consistency sets, and sampling inference developed here are post hoc analyses of the frozen samples. We retained the original protocol and its SHA-256 digest.

\subsection{Distribution of Missing Historical States}\label{app:A.2}

\begin{table}[htbp]
\centering
\caption{Records with incomplete state information and endpoints whose states could not be verified. We count both endpoints of each transfer, sender and recipient, without deduplicating addresses. All counts are unweighted. The two reasons for missing state information are tallied by endpoint.}\label{tab:A2}
\scriptsize
\setlength{\tabcolsep}{2.5pt}
\renewcommand{\arraystretch}{1.15}
\begin{tabular}{@{}>{\raggedright\arraybackslash}p{0.15\textwidth}>{\raggedleft\arraybackslash}p{0.10\textwidth}>{\raggedleft\arraybackslash}p{0.12\textwidth}>{\raggedleft\arraybackslash}p{0.14\textwidth}>{\raggedleft\arraybackslash}p{0.12\textwidth}>{\raggedleft\arraybackslash}p{0.11\textwidth}>{\raggedleft\arraybackslash}p{0.13\textwidth}@{}}
\toprule
\textbf{\hspace{0pt}Sample} & \textbf{\hspace{0pt}Eligible records} & \textbf{\hspace{0pt}Both endpoints known} & \textbf{\hspace{0pt}Incomplete records} & \textbf{\hspace{0pt}Unknown endpoints} & \textbf{\hspace{0pt}Created in block} & \textbf{\hspace{0pt}State change check unavailable} \\
\midrule
Earlier formal sample & 42,543 & 42,442 & 101 & 101 & 99 & 2 \\
Later period & 41,171 & 40,984 & 187 & 190 & 190 & 0 \\
\bottomrule
\end{tabular}
\end{table}

Three later-period self-transfers have unresolved states at both endpoints, so 187 incomplete records correspond to 190 unknown endpoints. Unresolved states cluster overwhelmingly at addresses created inside the sampled block (99 of 101 earlier; 190 of 190 later). We neither assume missingness at random nor backfill historical states from later code. When incomplete records are restored, resolved endpoints retain their grouping constraints and both ends of a self-transfer share one label; Table C2 compares transaction-tied and record-level relaxations.

\newpage
\section{Proofs of Propositions 1--5 and Counterexample Constructions}\label{app:B}

This appendix provides complete proofs for Propositions 1--5 in Section 3 along with cross-period counterexample constructions. Throughout, attainable means realized by at least one admissible labeling for the given ledger and grouping rule.

\subsection{Admissible Labelings and Monotonicity (Proposition 1)}\label{app:B.1}

\textbf{Proof of Proposition 1.} Using the notation and grouping definitions of Section 3.2 (${x}_{i}=1$ for wallet W and ${x}_{i}=0$ for contract C), any admissible labeling $x$ can be reached from all-W by switching groups to C one by one. Switching the remaining groups then reaches all-C. If each step cannot decrease the metric, every labeling lies between the all-W and all-C values, and both extremes are admissible and hence attained. The nonincreasing case is symmetric, and the result carries over to any restricted feasible set containing both uniform extremes.

For record $e$, the at-least-one-contract indicator $1-{x}_{{u}_{e}}{x}_{{v}_{e}}$ cannot decrease when any group switches from W to C. Nonnegative weighted sums, division by a fixed positive denominator, and transaction-level means or maxima preserve monotonicity (with self-transfer endpoints sharing one label). Filtering rules that alter the denominator require separate analysis.

When records with unresolved historical states are included, known endpoints retain their grouping constraints while unresolved endpoints enter as binary free variables. Both ends of any self-transfer share one variable, and transaction-tied runs merge identical unknown addresses within each transaction. The uniform extremes in Propositions 1 and 3 then range over all free variables rather than verified delegation groups alone.

\subsection{A Linear-Time Criterion for a Single-Period Directional Statistic (Proposition 3)}\label{app:B.2}

Contract all fixed W nodes into a source and all fixed C nodes into a sink. For each ordered pair of groups, sum the weights of the records in that direction to obtain the edge weight. Let $K$ denote the total weight from the source to the sink, ${a}_{i}$ the total weight from the source to variable group $i$, ${b}_{i}$ the total weight from $i$ to the sink, and ${c}_{ij}$ the total weight from group $i$ to a distinct group $j$. Transfers from a fixed C node, transfers to a fixed W node, and transfers within a group always contribute zero to the numerator. All remain in the denominator.

\[
F(x)=K+\sum_{i}{a}_{i}(1-{x}_{i})+\sum_{i}{b}_{i}{x}_{i}+\sum_{i\neq j}{c}_{ij}{x}_{i}(1-{x}_{j}).
\]

\textbf{Proof of Proposition 3.} With a fixed positive denominator, comparing numerators is equivalent to comparing shares. Adapting single-variable checks from binary quadratic optimization~\citep{r18}, Let the starting labeling $z$ be the uniform labeling with the larger value, breaking ties arbitrarily. Write ${z}^{T}$ for the labeling obtained by switching sides only for the groups in $T$. Let ${d}_{i}=F({z}^{\{i\}})-F(z)$. Comparing the edges that enter and leave the count gives

\[
{d}_{i}=\begin{cases} {a}_{i}+\sum_{j\neq i}{c}_{ji}-{b}_{i}, & z=\text{all W}, \\ {b}_{i}+\sum_{j\neq i}{c}_{ij}-{a}_{i}, & z=\text{all C}. \end{cases}
\]

An edge with neither endpoint in $T$ makes the same contribution before and after the switch. If exactly one endpoint lies in $T$, switching that group alone accounts for the full change. If both endpoints lie in $T$ and belong to different groups, the edge is counted neither before nor after the joint switch. Yet exactly one of the two individual switches counts this directed edge. We must therefore subtract its weight once when summing the individual changes. We account for each direction separately and make no deduction for edges within a group. For either starting labeling, this gives

\[
G(T)=F({z}^{T})-F(z)=\sum_{i\in T}{d}_{i}-\sum_{\begin{aligned} i,j\in T \\ i\neq j \end{aligned}}{c}_{ij}.
\]

If ${d}_{i}>0$ for some $i$, switching that group alone gives a value above the larger of the two uniform values. This proves necessity. If every ${d}_{i}\leq 0$, then for any $T\subseteq {T}^{'}\subseteq V$, enlarging the switched set cannot increase the first sum or decrease the nonnegative weight subtracted in the second sum. Hence

\[
G(V)\leq G({T}^{'})\leq G(T)\leq G(\emptyset )=0.
\]

The starting labeling attains the maximum, and switching all groups gives the other uniform labeling, which attains the minimum. This proves sufficiency. If the two uniform values coincide and the criterion holds, all admissible labelings yield that value. The comparison covers all admissible labelings. The uniform labelings may attain both bounds even when some intermediate values are unattainable. The proof applies to nonnegative edge weights in a single period and does not extend to signed cross-period differences.

\textbf{Computation and scope.} A single scan of the records, indexed by group, suffices to compute both uniform values and all single-group changes. For each group, we accumulate incoming and outgoing weights for transfers involving fixed endpoints and the weighted in-degree and out-degree across variable groups. With a given group index and constant-cost additions and comparisons, this takes $O(|V|+|E|)$ time and $O(|V|)$ space for the accumulators beyond the input. With arbitrary-precision integers, the bit complexity also depends on the bit length of the weights. If the criterion fails, switching any group with a positive increment yields a counterexample exceeding both uniform values. Whether this change also crosses the threshold of interest requires a separate check.

\subsection{Exact Bounds and Recovery of the Labelings (Proposition 2)}\label{app:B.3}

\textbf{Lower bound.} In the directed graph of Section B.2, the source must be on the W side and the sink on the C side. Each labeling defines a source--sink cut, and every source--sink cut defines an admissible labeling. With the edge from the source to the sink retained, the cut capacity is exactly $F(x)$. If this edge is removed before computation, its weight $K$ must be added back to the cut capacity. A minimum directed source--sink cut therefore gives the minimum numerator~\citep{r07,r16}. For contract-to-wallet transfers, reverse the original edges before discarding terms that cannot contribute.

\textbf{Upper bound.} Given an undirected maximum-cut instance, replace each undirected edge with two oppositely directed arcs of the same weight. All original nodes can be labeled independently, and the fixed source and sink may be isolated. If the endpoints have the same label, neither arc contributes. If their labels differ, exactly one arc goes from W to C and contributes the original edge weight. Thus the maximum cut weight in the original graph equals the maximum numerator in the constructed instance. For nonempty instances with unit weights, division by the fixed positive denominator leaves the optimal partition unchanged. Computing the exact upper bound on general graphs is therefore NP-hard~\citep{r08}. This is a worst-case result.

\textbf{Eliminating one group at a time.} Decompose the numerator into a constant, unary terms, and pairwise terms. Solve the minimization and maximization problems separately. For minimization, collect all remaining terms containing variable $i$ in ${H}_{i}$. The other terms are independent of that variable. Let ${N}_{i}$ be the set of other variables appearing in the collected terms. For each combination of labels on ${N}_{i}$, denoted by $y$, replace the collected terms by

\[
{h}_{i}(y)={\operatorname{min}}_{b\in \{0,1\}}\sum_{h\in {H}_{i}}h(b,y).
\]

Also record a choice attaining the minimum. For any fixed assignment to all remaining variables, the minimum over the variables processed so far is the same before and after the replacement. Applying this equality successively yields the global minimum. Recover a labeling by following the recorded choices in reverse order. Replacing minimization with maximization gives the other bound. The design weights used here are rational. Within each period we multiply all weights by a common positive integer to obtain integer weights without changing the ratio for that period. We compute all extrema and replay the labelings before rounding the values for display.

If the current step involves $k$ other variables, its conditional table has ${2}^{k}$ rows, with two choices compared in each row. The largest $k$ under the chosen elimination order determines the maximum table size. It includes dependencies introduced by earlier elimination steps~\citep{r19}. The number of nodes, number of edges, or maximum degree of the original graph alone cannot determine the induced width. If a preset computational limit is exceeded, we report the computation as incomplete and draw no conclusion from local optima.

\textbf{Solution procedure.} The pseudocode below corresponds to the core implementation of \texttt{HybridAudit}. We first map each record's endpoints to fixed sides or variable groups, retain the original denominator, and construct the interaction graph from nonzero directed terms. Each unary term contributes a node, and each pairwise term creates an undirected edge between the two corresponding nodes. Isolated nodes are retained. The objective accounts for the two directions separately.

Input a constant, unary terms, and directed pairwise terms with a positive denominator
If single-period weights are nonnegative and the test in Proposition 3 passes, return both uniform labelings
Plan eliminations by current minimum degree, breaking ties lexicographically by group ID
 Save the remaining neighbors, connect every pair of them, and remove the group
 If the width or cumulative row limit is exceeded, report the limit violation
For minimization and maximization separately
 For each group i in the plan
 Collect all remaining terms H containing i
 For each labeling y of the other groups in H
 Sum H with i labeled wallet and again with i labeled contract
 Store the conditional optimum and the corresponding choice in row y
 Replace H by the conditional value table, retaining the choices for backtracking
 Recover the full labeling in reverse order and recount to verify the objective
Return both bounds and their respective labelings

Breaking ties lexicographically by group ID makes the elimination order reproducible for a given input. After we drop terms that never contribute to the numerator, groups absent from the objective can take any admissible label. Replay must still respect the original grouping and cross-period consistency constraints. The signed objective in Section B.4 goes directly to variable elimination. Section C.1 give the limits, comparisons across orders, and measured performance.

\subsection{A Shared Labeling Across Periods}\label{app:B.4}

The earlier and later periods use a common group index, with one variable for each shared label. An address uses its variable label only when it appears as a hybrid account. Let ${w}_{ij}^{(0)}$ and ${w}_{ij}^{(1)}$ be the total transfer weights for the same ordered pair of groups in the two periods, assigning zero weight to a missing edge. The corresponding coefficient in the joint numerator is

\[
{q}_{ij}={D}_{0}{w}_{ij}^{(1)}-{D}_{1}{w}_{ij}^{(0)}.
\]

Apply the elimination procedure of Section B.3 to the signed graph to obtain both extrema. Multiplying by $100/({D}_{0}{D}_{1})$ gives the bounds on the change in percentage points. Signed coefficients preserve the equality used in each elimination step but can violate the nonnegativity condition in Section B.2. If ${R}_{t}$ has single-period bounds $[{L}_{t},{U}_{t}]$, choosing the extrema separately guarantees only that

\[
100({L}_{1}-{U}_{0})\leq {\operatorname{min}}_{x}\Delta (x)\leq {\operatorname{max}}_{x}\Delta (x)\leq 100({U}_{1}-{L}_{0}).
\]

The leftmost inequality holds with equality if and only if a single labeling attains both the lower bound in the later period and the upper bound in the earlier period. The symmetric condition applies to the rightmost inequality. A shared labeling does not require every group to appear in both periods.

\textbf{Signed differences break the single-period criterion.} Suppose the earlier period contains just one transfer from A to B, and the later period just one transfer between ordinary wallets. Both uniform labelings yield zero change. Starting from all W, switching any single group cannot increase the difference. Yet assigning A to W and B to C yields a difference of $-$100 percentage points. The criterion misses the lower bound.

\begin{table}[htbp]
\centering
\caption{Passing the single-period criterion in both periods is insufficient to establish the direction of change. Assume equal weights for all records. The table counts records in the following four directions in each period.}\label{tab:B1}
\footnotesize
\setlength{\tabcolsep}{6pt}
\renewcommand{\arraystretch}{1.15}
\begin{tabular}{@{}>{\raggedright\arraybackslash}p{0.46\textwidth}rr@{}}
\toprule
\textbf{\hspace{0pt}Transfer} & \textbf{\hspace{0pt}Earlier period} & \textbf{\hspace{0pt}Later period} \\
\midrule
Ordinary wallet to A & 3 & 2 \\
Ordinary wallet to B & 1 & 6 \\
Ordinary wallet to ordinary contract & 1 & 4 \\
Between ordinary wallets & 5 & 8 \\
Total & 10 & 20 \\
\bottomrule
\end{tabular}
\end{table}

In both periods, only edges from fixed wallets to variable groups can change the count, so monotonicity holds in each period. The share rises from 10\% to 20\% under all W and from 50\% to 60\% under all C, an increase of 10 percentage points in both cases. Yet assigning A to C and B to W yields a decline from 40\% to 30\%. Assigning A to W and B to C yields an increase from 20\% to 50\%. This hypothetical example also tests the case of unequal denominators.

\subsection{Trade-Off Between Necessary Conditions and Guaranteed Gain (Proposition 4)}\label{app:B.5}

\textbf{Setup and single-group release bound.} Normalize total transfer weight in each period to 1. Matching the percentage-point lower bound $L(S)$ in Section 3, write the normalized proportion lower bound as $\ell =\ell (S)=L(S)/100=\delta /100>0$ and define the marginal proportion loss from dropping constraint $i\in S$ as ${d}_{i}=\ell (S)-\ell (S\setminus \{i\})$. In each period $t\in \{0,1\}$, keep only non-constant arcs whose W$\rightarrow$C contribution depends on variable labels, dropping self-loops, fixed-C outgoing arcs, fixed-W incoming arcs, and fixed W$\rightarrow$C arcs while keeping denominator 1. Let ${O}_{it},{I}_{it}$ be group $i$'s normalized outgoing and incoming weights. Take a labeling attaining $\ell (S\setminus \{i\})$. If $i$ already shares one label across periods, then ${d}_{i}=0$. If $i$ is W in period 0 and C in period 1, aligning either period produces an admissible labeling under $S$ and increases the objective by at most ${O}_{i0}$ or ${O}_{i1}$. Symmetrically, if $i$ is C in period 0 and W in period 1, aligning either period costs at most ${I}_{i0}$ or ${I}_{i1}$. Choosing the cheaper period gives
\[
{d}_{i}\leq {b}_{i}=\operatorname{max}\{\operatorname{min}({O}_{i0},{O}_{i1}),\operatorname{min}({I}_{i0},{I}_{i1})\}.
\]

\textbf{Necessity via two-bin capacity.} Partition $S$ into disjoint outgoing and incoming bins ${S}_{\text{out}},{S}_{\text{in}}$ according to whether the outgoing or incoming term attains ${b}_{i}$ (breaking ties arbitrarily). The all-C labeling satisfies every consistency constraint in $S$, so ${R}_{1}(0)\geq \ell +{R}_{0}(0)\geq \ell$. Every period-1 arc counted under all-C has a fixed-W sender, which is disjoint from all variable-group outgoing arcs; outgoing arcs of distinct variable groups are also pairwise disjoint. Symmetrically, the all-W labeling is admissible and claims at least weight $\ell$ from fixed-C recipients in period 1, disjoint from all pairwise-disjoint variable-group incoming arcs. Both bins therefore obey capacity $1-\ell$:
\[
\sum_{i\in {S}_{\text{out}}}{d}_{i}\leq \sum_{i\in {S}_{\text{out}}}{O}_{i1}\leq 1-\ell ,\;\sum_{i\in {S}_{\text{in}}}{d}_{i}\leq \sum_{i\in {S}_{\text{in}}}{I}_{i1}\leq 1-\ell .
\]
If $k\geq 1$ constraints are individually necessary (dropping any one yields a nonpositive bound), each satisfies ${d}_{i}\geq \ell$. By the pigeonhole principle, at least one bin holds at least $\lceil k/2\rceil$ necessary groups, yielding
\[
\lceil k/2\rceil \ell \leq 1-\ell \;\Rightarrow \;\delta =100\ell \leq \frac{100}{\lceil k/2\rceil +1}.
\]

\textbf{Tight construction for every positive integer k.} Set $p=\lceil k/2\rceil$, $q=\lfloor k/2\rfloor$, and $\ell =1/(p+1)$, so $p\ell =1-\ell$ and $q\ell \leq 1-\ell$. Split the $k$ variable groups into $p$ supply groups (outgoing bin) and $q$ demand groups (incoming bin). Pair the first $q$ supply groups one-to-one with the $q$ demand groups using arcs of weight $\ell$; when $k$ is odd, connect the remaining $p-q\in \{0,1\}$ supply group to fixed C with weight $\ell$. Place identical copies of these variable arcs (total weight $1-\ell$) in both periods, plus fixed W$\rightarrow$W of weight $\ell$ in period 0 and fixed W$\rightarrow$C of weight $\ell$ in period 1. Under full consistency, identical variable arcs cancel identically, giving $\ell (S)=\ell =1/(\lceil k/2\rceil +1)$. Releasing any supply group (W earlier, C later, partner C) or demand group (C earlier, W later, partner W) lowers the difference to 0. For $k=3$, assign weight 1/3 to A$\rightarrow$B and 1/3 to D$\rightarrow$fixed C in both periods, plus 1/3 fixed W$\rightarrow$W earlier and 1/3 fixed W$\rightarrow$C later. This network attains 33.33 percentage points, and dropping any group lowers the bound to 0.

\textbf{Positive-threshold corollary and verification.} More generally, if a claim requires the change to strictly exceed $\tau \geq 0$ percentage points with guaranteed excess margin $m=L(S)-\tau >0$, the same argument yields
\[
m\leq \frac{100-\tau }{\lceil k/2\rceil +1},\;0\leq \tau <100.
\]
which is attained by shifting the fixed-arc weights accordingly. Exhaustive checks confirmed the bound across all 313,600 ordered pairs of 3-group, 3-edge multigraphs (2,527 strictly positive pairs) and 24 tight constructions (12 at zero threshold and 12 at positive thresholds for $k=1,\ldots,12$). This completes the proof.

\subsection{Stopping Verification and Choosing a Fixed List (Proposition 5)}\label{app:B.6}

Given an admissible set $X$, a statistic $T$, and a threshold $\tau$, let $f(x)=1\{T(x)>\tau \}$. Let $L$ and $U$ be the minimum and maximum of $T$ attainable over the admissible set. If $L>\tau$, then $f$ is identically 1. If $U\leq \tau$, then $f$ is identically 0. Otherwise, $L\leq \tau <U$, and the two extremal labelings give opposite answers. A claim that the statistic is strictly below the threshold requires $U<\tau$. We make no determination when the denominator is zero.

\textbf{Proof of Proposition 5.} Following the definition of a pivotal variable~\citep{r20}, let ${K}_{f}$ be the set of groups for which two labelings differing in only that bit give different values of $f$. Each variable group can independently take either label. Verification is error-free and covers every relevant record for each selected group. A fixed verification list $Q$ guarantees a determination if and only if any two labelings that agree on $Q$ give the same answer.

If $Q$ omits a pivotal group $i$, the two labelings in the definition agree on the entire list but give different answers. Thus ${K}_{f}\subseteq Q$ is necessary. Conversely, suppose $Q$ contains every pivotal group. Take any two labelings that agree on $Q$. One can be transformed into the other by switching the remaining differing labels one at a time. Independent choices ensure that every step is admissible. Each step changes only a nonpivotal group and leaves the answer unchanged. This proves sufficiency.

Establishing that a group is pivotal requires a pair of labelings differing only in that group's label. Two extremal labelings may differ in many groups, so the groups on which they differ need not coincide with the set of pivotal groups. Finding some pivotal groups gives a lower bound on the size of a fixed verification list. This bound remains valid even if other pivotal groups have yet to be identified. The result provides no adaptive strategy, estimate of actual investigation costs, or estimate of how often public information permits verification.

\section{Computational Verification, Sampling Inference, and Complete Results}\label{app:C}

Section C.1 summarizes solver performance, independent MILP checks across the 24 fixed-sample instances in Section 5.2, and 551-scenario optimality verification for Table 8. Sections C.2--C.3 derive the stratified ratio linearization and conservative sampling margin for Section 4.4. Section C.4 details block resampling, leave-one-block-out checks, and complete tables for Fig. 4 and Section 5.5.

\subsection{Variable Elimination, MILP Verification, and Minimum-Set Certification}\label{app:C.1}

\textbf{Variable elimination and induced width.} Cross-period bounds across all 24 fixed-sample instances (2 directions $\times$ 3 state treatments $\times$ 4 grouping rules) use minimum-degree variable elimination with lexicographic tie-breaking. Maximum induced width is 9 and maximum local table size is 512 rows (both under delegation-target grouping, which uses at most 3,508 cumulative rows per pass). Across all 24 instances, cumulative rows per pass peak at 24,690 (for \texttt{CW.full.endpoint}), well below the default limits of width 16 and 8,000,000 rows, so every instance solves exactly without truncation. Reversed tie-breaking and minimum-fill orderings yield identical widths across all 24 instances, whereas a graph-blind lexicographic order exceeds width 16 on 12 instances.

\textbf{Independent MILP cross-check.} An independent loader linearizes each non-self-loop arc via continuous variable ${y}_{uv}$ and binary wallet indicators ${x}_{u},{x}_{v}\in \{0,1\}$:
\[
0\leq {y}_{uv}\leq 1,\;{y}_{uv}\leq {x}_{u},\;{y}_{uv}\leq 1-{x}_{v},\;{y}_{uv}\geq {x}_{u}-{x}_{v}.
\]
We solve the MILP with SciPy/HiGHS at zero relative gap and re-evaluate each solution using exact integer weights. Across three runs (144 optimal calls), all 48 endpoints match across all 24 instances. Table C1 summarizes scale and median runtimes by grouping (AMD Ryzen 9 7845HX, Python 3.13, SciPy 1.18).

\begin{table}[htbp]
\centering
\caption{Solver scale, median runtime, and independent MILP verification across 24 cross-period instances. Each row aggregates the 6 instances (2 directions $\times$ 3 state treatments) for one grouping rule; runtimes report the median across instances of three-run medians.}\label{tab:C1}
\scriptsize
\setlength{\tabcolsep}{2pt}
\renewcommand{\arraystretch}{1.15}
\begin{tabular}{@{}>{\raggedright\arraybackslash}p{0.13\textwidth}>{\raggedright\arraybackslash}p{0.115\textwidth}>{\raggedleft\arraybackslash}p{0.095\textwidth}>{\raggedleft\arraybackslash}p{0.085\textwidth}>{\raggedleft\arraybackslash}p{0.095\textwidth}>{\raggedleft\arraybackslash}p{0.095\textwidth}>{\raggedleft\arraybackslash}p{0.145\textwidth}>{\centering\arraybackslash}p{0.10\textwidth}@{}}
\toprule
\textbf{\hspace{0pt}Grouping rule (6 instances each)} & \textbf{\hspace{0pt}Variables} & \textbf{\hspace{0pt}Induced width} & \textbf{\hspace{0pt}Max table rows} & \textbf{\hspace{0pt}Elim. median (ms)} & \textbf{\hspace{0pt}MILP median (ms)} & \textbf{\hspace{0pt}Peak RAM (MiB, Elim / MILP)} & \textbf{\hspace{0pt}Bounds matched} \\
\midrule
Uniform & 1--161 & 0--1 & 1--2 & 0.9 & 16.1 & 23.8 / 75.8 & 12/12 \\
Delegation target & 156--344 & 9 & 512 & 28.0 & 53.9 & 24.1 / 78.9 & 12/12 \\
Address & 7,505--9,154 & 3 & 8 & 99.9 & 985.7 & 37.0 / 142.0 & 12/12 \\
Record endpoint & 13,493--19,501 & 1 & 2 & 166.5 & 997.3 & 43.6 / 151.7 & 12/12 \\
\textbf{All 24 instances} & \textbf{1--19,501} & \textbf{0--9} & \textbf{1--512} & \textbf{57.7} & \textbf{400.7} & \textbf{$\leq$43.6 / $\leq$151.7} & \textbf{48/48} \\
\bottomrule
\end{tabular}
\end{table}

\textbf{Minimum consistency sets, pruning certificate, and 551-scenario optimality (main Table 8).} For all six delegation-target configurations in Table 8, single-group removals first identify the indispensable core present in every sufficient set. Exact integer branch-and-bound then enumerates every minimum-cardinality sufficient set on the original sample using exact integer zero-threshold checks. Search pruning directly applies the single-group capacity bound from Appendix B.5. Given currently selected constraints $X$, remaining candidates $Y$, and at most $r$ further additions, let ${B}_{i}=100{b}_{i}$ denote each candidate's single-group bound in percentage points. Starting from a labeling attaining $L(X)$ and aligning the groups in $T$ sequentially raises the objective by at most ${B}_{i}$ per step, yielding
\[
\max_{T\subseteq Y,\;|T|\leq r}L(X\cup T)\leq L(X)+\sum_{i\in {\operatorname{Top}}_{r}(Y)}{B}_{i},\;{B}_{i}=100\;{b}_{i}.
\]
where ${\operatorname{Top}}_{r}(Y)$ selects the $r$ largest values in $Y$. Whenever the right-hand side is nonpositive, the entire branch cannot certify an increase and is pruned safely. We evaluate 551 scenarios (the original sample plus 550 leave-one-block-out runs adjusting the affected stratum weight from M/n to M/(n$-$1)). The positive full-model omission with the smallest margin defines a necessary subproblem whose exact minimum size lower-bounds the joint problem; for instance, omitting block 26,204,421 proves no 13-target set suffices for known-state W$\rightarrow$C. Verifying one fixed set of matching size across all 551 scenarios via independent integer variable elimination certifies global optimality, with matching lower and upper bounds across all six configurations in Table 8.

\subsection{Stratified Ratio Estimation Under a Fixed Labeling}\label{app:C.2}

We first hold the labeling fixed and estimate how the share would vary if we drew a different sample of blocks. In each period, the target population consists of the blocks that remained eligible after the exclusions specified in the protocol. The sampling unit is a block. We treat the hash-based draws as independent simple random samples without replacement across strata and assume that the two periods are sampled independently. Stratum $h$ contains ${N}_{h}$ eligible blocks. We draw ${n}_{h}$ of them to form the sample ${s}_{h}$. Block $b$ contributes ${y}_{b}(x)$ to the numerator and ${d}_{b}$ to the denominator. The labeling $x$ includes the labels assigned to unknown endpoints. Each analysis fixes the set of records to include before varying $x$, so the denominator remains constant.

\begin{itemize}
\setlength{\itemsep}{2pt}
\item For directional comparisons across the three stablecoins combined, ${d}_{b}$ counts the records included from the block, and ${y}_{b}$ counts those in the specified direction. Self-transfers count toward the denominator and cannot cross categories.
\item For USDT, the log-level denominator is the number of eligible records. The other two measures both use the number of transactions containing eligible USDT records. For the transaction-balanced measure, the numerator sums the fractions of records involving a contract within individual transactions. For the transaction-any measure, the numerator counts transactions with at least one such record.
\item In the analysis restricted to records with both endpoint states known, we filter records before grouping them by transaction. Once we include records with incomplete state information, some transactions enter the denominator for the first time. Blocks with no qualifying records remain in their sampling strata and contribute zero to both totals.
\end{itemize}

Omitting the period subscript, let ${w}_{h}={N}_{h}/{n}_{h}$. The weighted share and block residual are given by

\[
\widehat{D}=\sum_{h}{w}_{h}\sum_{b\in {s}_{h}}{d}_{b},\;\widehat{R}(x)=\frac{{\sum }_{h}{w}_{h}{\sum }_{b\in {s}_{h}}{y}_{b}(x)}{\widehat{D}},\;{e}_{b}(x)={y}_{b}(x)-\widehat{R}(x){d}_{b}.
\]

All strata within a period have the same sample size, so the common factor $1/{n}_{h}$ cancels in the ratio. We use the full weights for variance estimation. We apply a first-order linearization to the ratio under a fixed labeling~\citep{r21} and estimate sampling variability from the within-stratum sample variances of the residuals, with a finite population correction. Writing ${\overline{e}}_{h}$ for the within-stratum sample mean residual, we obtain

\[
\widehat{V}(\widehat{R})=\frac{1}{{\widehat{D}}^{2}}\sum_{h}\frac{{N}_{h}^{2}(1-{n}_{h}/{N}_{h})}{{n}_{h}({n}_{h}-1)}\sum_{b\in {s}_{h}}({e}_{b}-{\overline{e}}_{h}{)}^{2}.
\]

The standard error of the change between periods is $100\sqrt{{\widehat{V}}_{0}+{\widehat{V}}_{1}}$ percentage points. Both periods share one labeling, and we compute the variance for each sample under its own sampling design.

\subsection{Conservative Sampling Margin Under Variable Labelings}\label{app:C.3}

\textbf{Why is the least favorable sample labeling alone insufficient?} Assume that the grouping and feasible set are specified for the population and that labels for unsampled groups can be filled in freely. Let $\Delta (x)$ denote the population change, ${x}_{*}$ a fixed labeling that minimizes this change in the population, and $\ell (x)$ a one-sided lower limit for each fixed labeling. For every sample,

\[
{\operatorname{inf}}_{x}\ell (x)\leq \ell ({x}_{*}).
\]

If the lower limit for the fixed labeling ${x}_{*}$ has valid coverage under repeated sampling, the left-hand side also provides a conservative lower limit for the population minimum. The same argument applies to the upper limit. The argument relies on a fixed rule attaining the population extremum. Treating a labeling selected from the sample as if it had been specified in advance would ignore the possibility that a different sample could yield a different optimal labeling.

\textbf{Grouping by address or by delegation target.} Let ${r}_{-},{r}_{+}$ denote the minimum and maximum sample ratios for one period. For each block, we examine each record to count how many must contribute to the numerator and how many could contribute, denoted by ${l}_{b},{u}_{b}$, respectively. Even when we relax consistency across records, we exclude self-loops within the same label group from the numerator. Since ${l}_{b}\leq {y}_{b}(x)\leq {u}_{b}$, every feasible labeling satisfies

\[
|{e}_{b}(x)|\leq {q}_{b}=\operatorname{max}\{|{l}_{b}-{r}_{+}{d}_{b}|,\text{}|{u}_{b}-{r}_{-}{d}_{b}|\}.
\]

Centering the residuals within a stratum cannot increase their sum of squares. We therefore substitute ${\sum }_{b\in {s}_{h}}{q}_{b}^{2}$ for the within-stratum sum of squares in C.2 to obtain an upper bound ${\overline{V}}_{t}$ on the linearized variance estimate in each period. Let $B=100\sqrt{{\overline{V}}_{0}+{\overline{V}}_{1}}$. Denote by $m,M$ the minimum and maximum sample changes obtained by jointly optimizing over a shared labeling. Extending these endpoints outward gives

\[
[\;m-zB,\text{}M+zB\;].
\]

We use the single-period extrema only to estimate the margin for sampling error. We always compute $m,M$ using a shared labeling across periods. The bound $B$ applies to the linearized standard error computed from this sample. Its interpretation in terms of the true design-based standard error still depends on the sampling approximation. The degree of conservatism can vary across grouping rules, so the widths of the resulting intervals cannot be used to rank those rules. Some interior points of an interval may have no corresponding labeling.

\textbf{Other grouping rules and USDT.} For uniform labeling, we consider two fixed rules, assigning all hybrid accounts to wallets or all to contracts. Under each rule, we handle unknown endpoints record by record for the direction under study and compute lower and upper limits. We then take the smaller lower limit and the larger upper limit across the two rules. When grouping by record endpoint, we can determine the extreme contributions for each record directly. The USDT contract involvement measures are monotone. Assigning all unresolved endpoints to wallets yields the minimum, and assigning all to contracts yields the maximum. In each of these cases, we estimate standard errors under the corresponding fixed rules for the endpoints. We restrict shares to the range from 0\% to 100\% and differences in shares to the range from $-$100 to 100 percentage points.

\textbf{Scope and conditions of the adjustment.} We compute approximate outer limits only for the $2\times 4+2\times 3=14$ ranges that include all eligible records and allow unknown endpoints to be labeled separately for each record. We adjust all 28 one-sided limits, both lower and upper, using the Bonferroni method~\citep{r22}. We use $z={\Phi }^{-1}(1-0.05/28)\approx 2.913726$, where $\Phi$ is the standard normal cumulative distribution function. Our target is simultaneous coverage of all 14 population ranges under repeated sampling, at a nominal level of 95\%. This approximation applies only to this post hoc family of comparisons. It does not cover earlier exploratory analyses or the selection of the research questions.

This interpretation requires positive population and sample denominators, a sufficiently small remainder in the ratio linearization, and a valid design-based normal approximation and variance estimator for the fixed rules attaining the population extrema. If individual blocks dominate the residual sum of squares, the approximation cannot support a definitive judgment on its own. We provide no finite-sample coverage guarantee.

\subsection{Resampling, Leave-One-Block-Out Checks, and Complete Results}\label{app:C.4}

We use independent PCG64 random streams for the earlier and later periods, with seeds \texttt{2026111902} and \texttt{2026120801}, respectively. In each replicate, we draw ${n}_{h}$ blocks with replacement within each stratum. All measures use the same draw counts within a replicate, and all records from each drawn block enter together. We recompute the denominators in every replicate. For comparisons across periods, we recompute both extrema within each replicate under the shared-labeling constraint. When leaving out a block, we multiply the weights of the remaining blocks in its stratum by ${n}_{h}/({n}_{h}-1)$. We treat a change in a directional share within ${10}^{-8}$ percentage points of zero as touching zero.

\begin{itemize}
\setlength{\itemsep}{2pt}
\item We considered both the records with known states at both endpoints and the full set of records. For each of these two samples, each transfer direction, and each of the four grouping rules, we ran 12,000 whole-block resampling replicates and 550 leave-one-block-out checks. In standard resampling checks, the transaction-tied unknown-state configuration computes fixed-sample bounds only. Leave-one-block-out checks for minimum consistency sets separately cover all six delegation-target configurations, including this state treatment.
\item For all three USDT counting measures, we report stratified resampling results. We do not report leave-one-block-out frequencies for USDT. The extrema can vary with the sample, and interpreting conventional resampling intervals requires additional conditions. See \citet{r23} on nonsmooth statistics. We use resampling only as a sensitivity check.
\item For the 24 comparisons across periods, an independent integer programming implementation checked all 48 sample endpoints. We also checked the standard errors for the labelings attaining 16 directional endpoints, along with 24 USDT endpoints and their standard errors. For resampling replicates 1, 6,000, and 12,000 and the case omitting block 26,381,653, we used integer arithmetic to spot-check a total of 128 endpoints. This spot check did not cover every replicate.
\end{itemize}

\begin{table}[htbp]
\centering
\caption{Change in directional shares across periods for the three stablecoins combined (percentage points). Each pair gives the lower and upper bounds on the later share minus the earlier share, in that order. The first three columns of results for each direction come from joint optimization on the fixed samples. The last column gives the approximate outer limits adjusted as in C.3, only for the analysis including all records and allowing unknown endpoints to vary by record. Some values between each pair of sample extrema may be unattainable.}\label{tab:C2}
\scriptsize
\setlength{\tabcolsep}{2pt}
\renewcommand{\arraystretch}{1.15}
\begin{tabular}{@{}>{\raggedright\arraybackslash}p{0.13\textwidth}>{\raggedright\arraybackslash}p{0.14\textwidth}>{\centering\arraybackslash}p{0.15\textwidth}>{\centering\arraybackslash}p{0.16\textwidth}>{\centering\arraybackslash}p{0.16\textwidth}>{\centering\arraybackslash}p{0.16\textwidth}@{}}
\toprule
\textbf{\hspace{0pt}Direction} & \textbf{\hspace{0pt}Grouping} & \textbf{\hspace{0pt}Both endpoints known} & \textbf{\hspace{0pt}Unknowns tied within transactions} & \textbf{\hspace{0pt}Unknowns free by record} & \textbf{\hspace{0pt}Approximate outer limits} \\
\midrule
W$\rightarrow$C & Uniform & [+2.660, +2.909] & [+2.559, +3.076] & [+2.544, +3.095] & [$-$0.620, +6.250] \\
W$\rightarrow$C & By target & [+0.157, +4.961] & [+0.064, +5.119] & [+0.044, +5.134] & [$-$4.047, +9.226] \\
W$\rightarrow$C & By address & [$-$6.831, +11.496] & [$-$6.908, +11.628] & [$-$6.925, +11.645] & [$-$12.634, +17.354] \\
W$\rightarrow$C & By record endpoint & [$-$7.486, +12.478] & [$-$7.561, +12.609] & [$-$7.578, +12.626] & [$-$11.289, +15.728] \\
C$\rightarrow$W & Uniform & [$-$7.433, $-$4.355] & [$-$7.551, $-$4.186] & [$-$7.602, $-$4.138] & [$-$11.830, $-$0.313] \\
C$\rightarrow$W & By target & [$-$9.992, $-$0.293] & [$-$10.095, $-$0.148] & [$-$10.146, $-$0.100] & [$-$17.742, +7.496] \\
C$\rightarrow$W & By address & [$-$15.908, +6.176] & [$-$15.990, +6.299] & [$-$16.041, +6.347] & [$-$25.349, +15.656] \\
C$\rightarrow$W & By record endpoint & [$-$23.153, +10.787] & [$-$23.216, +10.892] & [$-$23.267, +10.941] & [$-$28.345, +16.017] \\
\bottomrule
\end{tabular}
\end{table}

In Table C2, only the transaction-tied and record-level columns share identical denominators and isolate the effect of tying unknown endpoints within a transaction. Contract-to-wallet changes are solved separately because a record need not fall in either cross-group direction.

\begin{table}[htbp]
\centering
\caption{USDT contract involvement shares in the two periods (\%). The denominators are unweighted counts of records or transactions. We weight the shares according to the block sampling design. The log-level measure counts individual transfer logs. The transaction-balanced measure first computes the share within each transaction. The transaction-any measure checks whether at least one eligible record in a transaction involves a contract. Both transaction measures use the same denominator. A dash indicates that no outer limits are reported.}\label{tab:C3}
\scriptsize
\setlength{\tabcolsep}{2pt}
\renewcommand{\arraystretch}{1.15}
\begin{tabular}{@{}>{\raggedright\arraybackslash}p{0.11\textwidth}>{\raggedright\arraybackslash}p{0.15\textwidth}>{\raggedright\arraybackslash}p{0.14\textwidth}>{\raggedright\arraybackslash}p{0.14\textwidth}>{\centering\arraybackslash}p{0.18\textwidth}>{\centering\arraybackslash}p{0.18\textwidth}@{}}
\toprule
\textbf{\hspace{0pt}Period} & \textbf{\hspace{0pt}Records included} & \textbf{\hspace{0pt}Counting unit} & \textbf{\hspace{0pt}Denominator} & \textbf{\hspace{0pt}Sample bounds} & \textbf{\hspace{0pt}Approximate outer limits} \\
\midrule
Earlier & Known endpoints & Log-level & 24,175 & [36.34, 55.94] & --- \\
Earlier & Known endpoints & Transaction-balanced & 13,954 & [23.89, 30.20] & --- \\
Earlier & Known endpoints & Transaction-any & 13,954 & [24.35, 30.35] & --- \\
Later & Known endpoints & Log-level & 21,164 & [32.47, 52.00] & --- \\
Later & Known endpoints & Transaction-balanced & 15,157 & [21.70, 33.68] & --- \\
Later & Known endpoints & Transaction-any & 15,157 & [22.25, 33.74] & --- \\
Earlier & All records & Log-level & 24,228 & [36.37, 56.04] & [31.57, 60.83] \\
Earlier & All records & Transaction-balanced & 13,988 & [23.92, 30.37] & [21.92, 32.67] \\
Earlier & All records & Transaction-any & 13,988 & [24.39, 30.52] & [22.36, 32.83] \\
Later & All records & Log-level & 21,247 & [32.56, 52.19] & [28.97, 55.94] \\
Later & All records & Transaction-balanced & 15,197 & [21.72, 33.85] & [19.68, 36.32] \\
Later & All records & Transaction-any & 15,197 & [22.29, 33.92] & [20.21, 36.38] \\
\bottomrule
\end{tabular}
\end{table}

The fixed-list checks in Section 6.2 restrict to known-state USDT records (top six rows of Table C3, later upper bound 52.00\%), whereas Fig. 4b and transaction-level inference include all eligible records (bottom six rows).

\begin{table}[htbp]
\centering
\caption{Influence of individual blocks and robustness of the direction of change. We report only the eight directional comparisons that include all eligible records and allow unknown endpoints to vary by record. We fix a labeling that attains the sample minimum or maximum, decompose the two-period variance estimate into nonnegative block contributions as in C.2, and divide the largest contribution by their sum. The last two columns count how often the recomputed bounds touch or straddle zero in the 550 leave-one-block-out checks and the 12,000 resampling replicates, respectively.}\label{tab:C4}
\scriptsize
\setlength{\tabcolsep}{2pt}
\renewcommand{\arraystretch}{1.15}
\begin{tabular}{@{}>{\raggedright\arraybackslash}p{0.13\textwidth}>{\raggedright\arraybackslash}p{0.14\textwidth}>{\raggedleft\arraybackslash}p{0.12\textwidth}>{\raggedleft\arraybackslash}p{0.12\textwidth}>{\raggedright\arraybackslash}p{0.19\textwidth}>{\raggedright\arraybackslash}p{0.19\textwidth}@{}}
\toprule
\textbf{\hspace{0pt}Direction} & \textbf{\hspace{0pt}Grouping} & \textbf{\hspace{0pt}Largest block share at minimum} & \textbf{\hspace{0pt}Largest block share at maximum} & \textbf{\hspace{0pt}Leave-one-out ranges touching or crossing zero} & \textbf{\hspace{0pt}Resampled ranges touching or crossing zero} \\
\midrule
W$\rightarrow$C & Uniform & 79.01\% & 78.61\% & 0 & 3 \\
W$\rightarrow$C & By target & 74.54\% & 76.63\% & 19 & 6,626 \\
W$\rightarrow$C & By address & 60.48\% & 69.94\% & 550 & 12,000 \\
W$\rightarrow$C & By record endpoint & 60.06\% & 66.98\% & 550 & 12,000 \\
C$\rightarrow$W & Uniform & 20.69\% & 30.41\% & 0 & 0 \\
C$\rightarrow$W & By target & 24.73\% & 25.84\% & 11 & 6,148 \\
C$\rightarrow$W & By address & 24.72\% & 25.24\% & 550 & 12,000 \\
C$\rightarrow$W & By record endpoint & 12.00\% & 24.27\% & 550 & 12,000 \\
\bottomrule
\end{tabular}
\end{table}

In Table C4, the 74.54\% figure under delegation-target grouping is one block's share of the linearized variance estimate for that fixed extreme labeling, not its transfer or population variance share. Section 5.5 reports the single-block omission check on block 26,381,653.

\section{Fixed Verification Lists and Downstream Product Checks}\label{app:D}

\subsection{Fixed Verification Lists and Pivotal Lower Bounds on USDT}\label{app:D.1}

Holding known-state USDT transfer records fixed in each period, we test whether the contract-involvement share strictly exceeds 50\% under delegation-target grouping. For each fixed list, we enumerate all binary label outcomes and set unlisted targets to all-wallet and all-contract for conditional bounds. A lower bound above 50\% confirms a majority, an upper bound at most 50\% rules it out, and all other outcomes stay open.

\begin{table}[htbp]
\centering
\caption{Outcome enumeration for fixed USDT verification lists by budget. Potential-impact ranking sums weights of records whose inclusion can still change, while frequency ranking also counts records with a fixed-contract counterparty (counted once per target per record, breaking ties lexicographically). Outcomes sum to 2$^{k}$ as unweighted combinatorial counts.}\label{tab:D1}
\scriptsize
\setlength{\tabcolsep}{2pt}
\renewcommand{\arraystretch}{1.15}
\begin{tabular}{@{}>{\raggedright\arraybackslash}p{0.095\textwidth}>{\raggedright\arraybackslash}p{0.165\textwidth}>{\raggedleft\arraybackslash}p{0.085\textwidth}>{\raggedleft\arraybackslash}p{0.105\textwidth}>{\raggedleft\arraybackslash}p{0.105\textwidth}>{\raggedleft\arraybackslash}p{0.13\textwidth}>{\raggedleft\arraybackslash}p{0.14\textwidth}@{}}
\toprule
\textbf{\hspace{0pt}Period} & \textbf{\hspace{0pt}Ranking} & \textbf{\hspace{0pt}List length} & \textbf{\hspace{0pt}Majority} & \textbf{\hspace{0pt}No majority} & \textbf{\hspace{0pt}Unresolved} & \textbf{\hspace{0pt}Maximum remaining width (pp)} \\
\midrule
Earlier & Potential impact & 0 & 0 & 0 & 1 & 19.601 \\
Earlier & Potential impact & 1 & 0 & 1 & 1 & 13.136 \\
Earlier & Potential impact & 2 & 0 & 2 & 2 & 10.299 \\
Earlier & Potential impact & 3 & 0 & 4 & 4 & 8.597 \\
Earlier & Potential impact & 5 & 2 & 17 & 13 & 6.128 \\
Earlier & Potential impact & 10 & 179 & 671 & 174 & 2.763 \\
Earlier & Frequency & 10 & 179 & 671 & 174 & 2.763 \\
Later & Potential impact & 0 & 0 & 0 & 1 & 19.529 \\
Later & Potential impact & 1 & 0 & 1 & 1 & 14.270 \\
Later & Potential impact & 2 & 0 & 3 & 1 & 11.676 \\
Later & Potential impact & 3 & 0 & 7 & 1 & 9.568 \\
Later & Potential impact & 5 & 0 & 29 & 3 & 5.817 \\
Later & Potential impact & 10 & 0 & 972 & 52 & 2.618 \\
Later & Frequency & 10 & 0 & 972 & 52 & 2.618 \\
\bottomrule
\end{tabular}
\end{table}

At budget k = 10, potential-impact and frequency rankings give identical counts across every column of Table D1. If all ten targets verify as contracts, conditional ranges are 53.43\%--55.94\% earlier and 49.68\%--52.00\% later (one of 1,024 outcomes).

\textbf{A necessary condition for a fixed verification list.} In each period, we identified 11 distinct pivotal groups, each corresponding to a delegation target. For each target, a pair of labelings differs only in the label of that target's group. The corresponding weighted numerators ${Y}_{W},{Y}_{C}$ and the fixed weighted denominator $D$ satisfy $2{Y}_{W}\leq D<2{Y}_{C}$. Proposition 5 therefore rules out a guaranteed decision for any list of ten targets fixed in advance. We replayed 22 pairs of assignments across the two periods. This count does not imply 22 distinct targets. The number 11 is a proven lower bound for each period. This result leaves open the case of adjusting the list as verification proceeds. It requires no assumption that inspecting project code reveals the economic role of an account.

\subsection{Downstream Product Checks: Dune Queries and Artemis Local Denominators}\label{app:D.2}

This section documents the three downstream analytics checks cited in Sections 5.5 and 6.3 (Dune monthly query 9137537, Dune hourly query 9131263, and the Artemis local-denominator comparison, revisiting cases from~\citealt{r17}), specifying fixed inputs, rule changes, and scope.

\textbf{Monthly Dune query.} For query 9137537, we analyzed the 25 Ethereum records in the public preview separately from the independently reconstructed monthly candidates. For the monthly reconstruction, we examined successful transactions initiated during 2026-03 (UTC) by the four Ethereum sender addresses listed in the query. We retained only USDT and USDC candidates whose log sender was the outer transaction sender and whose recipient was outside those four addresses. Of the 77 candidates, 76 had recipients with no code, and the remaining recipient was an ordinary contract. Both rules selected the same 76 records. We could not fully reconstruct the original query's directories or its subsequent price filters.

\textbf{Hourly Dune query.} Query 9131263 uses each address's contract namespace and creation traces, among other criteria, to filter addresses. Given the limited availability of historical snapshots of the original directory and creation table, we used the code state at the end of the hour to construct two comparable address lists. The check covers 2025-12-20 from 22:46:23 UTC up to, but excluding, 23:46:23 UTC. It includes 336 PYUSD records, of which 8 have zero value, and is separate from the three-stablecoin sample in the main text. The original query treats the aToken and the zero address separately. We aggregate inflows and outflows by address and compute net inflow as inflow minus outflow.

\begin{table}[htbp]
\centering
\caption{PYUSD flows for address groups reconstructed for the same hour. The first two rows agree on address count, gross inflow, and net inflow. Agreement on these totals does not establish that the two groups contain exactly the same addresses.}\label{tab:D2}
\footnotesize
\setlength{\tabcolsep}{5pt}
\renewcommand{\arraystretch}{1.15}
\begin{tabular}{@{}>{\raggedright\arraybackslash}p{0.36\textwidth}rrr@{}}
\toprule
\textbf{\hspace{0pt}Group definition} & \textbf{\hspace{0pt}Addresses} & \textbf{\hspace{0pt}Gross inflow (PYUSD)} & \textbf{\hspace{0pt}Net inflow (PYUSD)} \\
\midrule
Published row of the original query & 210 & 450,423.025378 & $-$158,272.063338 \\
No code or a delegation designator at hour-end & 210 & 450,423.025378 & $-$158,272.063338 \\
Only addresses without code at hour-end & 208 & 167,817.710578 & $-$16,594.990785 \\
\bottomrule
\end{tabular}
\end{table}

The two reconstructed groups differ in gross inflow by 282,605.314800 PYUSD, or 62.74\% of the gross inflow in the second row. We separately checked the 7 records involving the two addresses that distinguish the lists. In each record, the address in question carried a delegation designator at the time of transfer. This record-level check did not cover every state change at other addresses during that hour.

\textbf{Comparison with the Artemis analytics platform.} We address the same question as \citet{r01} about the number of candidate transfers in a transaction. Using the 294 blocks in the formal sample for the earlier period, we pooled USDT and USDC and retained positive-value transfers with nonzero addresses and known states at both endpoints. We treated a transfer as a candidate only if both endpoints were labeled as wallets and grouped the records by transaction hash. We then relabeled hybrid accounts from contracts to wallets. Among transactions containing at least one candidate, the share with exactly one fell by 1.77 percentage points. The share of all candidate records originating from such single-candidate transactions fell by 24.54 percentage points. A transaction with multiple candidates contributes once to the first denominator and multiple records to the second. We lacked the original query, the list of bridge exclusions, and the original address labels. We therefore do not attribute these differences to the platform's reports.

\clearpage
\phantomsection


\addcontentsline{toc}{section}{References}
\begin{thebibliography}{35}
\providecommand{\natexlab}[1]{#1}
\providecommand{\url}[1]{{#1}}
\providecommand{\urlprefix}{URL }
\providecommand{\doi}[1]{\url{https://doi.org/#1}}
\providecommand{\eprint}[2][]{\url{#2}}

\bibitem[{Bach(2013)}]{r29}
Bach F (2013) Learning with submodular functions: A convex optimization
  perspective. Foundations and Trends in Machine Learning 6(2--3):145--373.
  \urlprefix\url{https://arxiv.org/abs/1111.6453}

\bibitem[{Bernasconi et~al(2026)Bernasconi, {Di Francesco Maesa}, Loporchio,
  Marino, Nocentini, and Ricci}]{r25}
Bernasconi A, {Di Francesco Maesa} D, Loporchio M, et~al (2026) Systematizing
  graph models for {Bitcoin} and designing algorithms for large-distance
  analysis. IEEE Transactions on Network Science and Engineering
  13:12133--12150. \doi{10.1109/TNSE.2026.3743291}

\bibitem[{Berry et~al(2021)Berry, Sirianni, Weber, An, and Macy}]{r14}
Berry G, Sirianni A, Weber I, et~al (2021) Estimating homophily in social
  networks using dyadic predictions. Sociological Science 8:285--307.
  \doi{10.15195/v8.a14}

\bibitem[{Buterin et~al(2024)Buterin, Wilson, Dietrichs, and
  {lightclient}}]{r06}
Buterin V, Wilson S, Dietrichs A, et~al (2024) {EIP-7702}: Set code for {EOAs}.
  Ethereum Improvement Proposals, no. 7702,
  \urlprefix\url{https://eips.ethereum.org/EIPS/eip-7702}

\bibitem[{Chemaya(2025)}]{r01}
Chemaya N (2025) An empirical analysis of stablecoin payment usage on
  {Ethereum}. Artemis Research,
  \urlprefix\url{https://about.artemis.ai/resources/an-empirical-analysis-of-stablecoin-payment-usage-on-ethereum}

\bibitem[{Chow et~al(2022)}]{r26}
Chow EPF, et~al (2022) Human papillomavirus vaccine coverage in male-male
  partnerships attending a sexual health clinic in {Melbourne}, {Australia}.
  Human Vaccines \& Immunotherapeutics 18(5):2068929.
  \doi{10.1080/21645515.2022.2068929}

\bibitem[{Cinelli et~al(2020)Cinelli, Peel, Iovanella, and Delvenne}]{r15}
Cinelli M, Peel L, Iovanella A, et~al (2020) Network constraints on the mixing
  patterns of binary node metadata. Physical Review E 102:062310.
  \doi{10.1103/PhysRevE.102.062310}

\bibitem[{Dechter(1999)}]{r19}
Dechter R (1999) Bucket elimination: A unifying framework for reasoning.
  Artificial Intelligence 113(1--2):41--85. \doi{10.1016/S0004-3702(99)00059-4}

\bibitem[{Deville(1999)}]{r21}
Deville JC (1999) Variance estimation for complex statistics and estimators:
  Linearization and residual techniques. Survey Methodology 25(2):193--203.
  \urlprefix\url{https://www150.statcan.gc.ca/n1/pub/12-001-x/1999002/article/4882-eng.pdf}

\bibitem[{{Ethereum.org}(2026)}]{r10}
{Ethereum.org} (2026) Transactions. Ethereum Developer Documentation,
  \urlprefix\url{https://ethereum.org/en/developers/docs/transactions/}

\bibitem[{Fang and Santos(2019)}]{r23}
Fang Z, Santos A (2019) Inference on directionally differentiable functions.
  The Review of Economic Studies 86(1):377--412. \doi{10.1093/restud/rdy049}

\bibitem[{Goemans and Williamson(1995)}]{r08}
Goemans MX, Williamson DP (1995) Improved approximation algorithms for maximum
  cut and satisfiability problems using semidefinite programming. Journal of
  the ACM 42(6):1115--1145. \doi{10.1145/227683.227684}

\bibitem[{Hechtl et~al(2025)Hechtl, Joblin, and Apel}]{r27}
Hechtl C, Joblin M, Apel S (2025) Is perceived gender related to contributions
  and standing in open-source software projects? Empirical Software Engineering
  30(5):123. \doi{10.1007/s10664-025-10653-x}

\bibitem[{Huang et~al(2026)Huang, Liu, Yang, Wu, and Wang}]{r11}
Huang M, Liu H, Yang S, et~al (2026) Revealing the dark side of smart accounts:
  An empirical study of {EIP-7702} incurred risks in blockchain ecosystem. In:
  Proceedings of the 35th {USENIX} Security Symposium, pp 1887--1905,
  \urlprefix\url{https://www.usenix.org/conference/usenixsecurity26/presentation/huang-mingyuan}

\bibitem[{Iyer and Bilmes(2020)}]{r30}
Iyer R, Bilmes J (2020) Concave aspects of submodular functions.
  \urlprefix\url{https://arxiv.org/abs/2006.16784}, \eprint{2006.16784}

\bibitem[{Kolmogorov and Zabih(2004)}]{r07}
Kolmogorov V, Zabih R (2004) What energy functions can be minimized via graph
  cuts? IEEE Transactions on Pattern Analysis and Machine Intelligence
  26(2):147--159. \doi{10.1109/TPAMI.2004.1262177}

\bibitem[{Kuo et~al(2015)Kuo, Wang, Walker, Carmichael, Ye, and Davidson}]{r31}
Kuo CT, Wang X, Walker PB, et~al (2015) Unified and contrasting cuts in
  multiple graphs: Application to medical imaging segmentation. In: Proceedings
  of the 21st {ACM SIGKDD} International Conference on Knowledge Discovery and
  Data Mining ({KDD}), pp 617--626, \doi{10.1145/2783258.2783318}

\bibitem[{Lewis and Glover(2017)}]{r18}
Lewis M, Glover F (2017) Quadratic unconstrained binary optimization problem
  preprocessing: Theory and empirical analysis. Networks 70(2):79--97.
  \doi{10.1002/net.21751}

\bibitem[{Li and Zhang(2012)}]{r16}
Li A, Zhang P (2012) Algorithmic aspects of homophyly of networks.
  \urlprefix\url{https://arxiv.org/abs/1207.0316v1}, \eprint{1207.0316v1}

\bibitem[{Masten and Poirier(2020)}]{r32}
Masten MA, Poirier A (2020) Inference on breakdown frontiers. Quantitative
  Economics 11(1):41--111. \doi{10.3982/QE1288}

\bibitem[{Montanaro(2010)}]{r33}
Montanaro A (2010) Nonadaptive quantum query complexity. Information Processing
  Letters 110(24):1110--1113. \doi{10.1016/j.ipl.2010.09.009}

\bibitem[{Mukhia et~al(2026{\natexlab{a}})Mukhia, Luwang, Nurujjaman,
  Chakraborty, Saha, and Hens}]{r04}
Mukhia K, Luwang SR, Nurujjaman M, et~al (2026{\natexlab{a}}) Statistical
  patterns in the {Ethereum} blockchain: Analysis of {EOAs} and smart contracts
  in {ERC20} token network. PLOS ONE 21(10):e0358972.
  \doi{10.1371/journal.pone.0358972}

\bibitem[{Mukhia et~al(2026{\natexlab{b}})Mukhia, Rai, Shrivastav, Ansari, and
  Nurujjaman}]{r02}
Mukhia K, Rai S, Shrivastav V, et~al (2026{\natexlab{b}}) Scaling laws of
  stablecoin transactions: Evidence from {USDT} and {USDC} on the {Ethereum}
  blockchain. \urlprefix\url{https://arxiv.org/abs/2608.09378v1},
  \eprint{2608.09378v1}

\bibitem[{{NIST/SEMATECH}(2012)}]{r22}
{NIST/SEMATECH} (2012) Bonferroni's method. In: e-Handbook of Statistical
  Methods. National Institute of Standards and Technology,
  \urlprefix\url{https://www.itl.nist.gov/div898/handbook/prc/section4/prc473.htm},
  section 7.4.7.3, updated 2012

\bibitem[{O'Donnell(2014)}]{r20}
O'Donnell R (2014) Analysis of {Boolean} Functions. Cambridge University Press,
  corrected arXiv edition, 2021, arXiv:2105.10386v1

\bibitem[{Oettershagen et~al(2026)Oettershagen, Konstantinidis, Ranjbar, and
  Italiano}]{r35}
Oettershagen L, Konstantinidis AL, Ranjbar F, et~al (2026) Consistent
  tie-strength labeling for multilayer strong triadic closure. Data Mining and
  Knowledge Discovery 40(4):46. \doi{10.1007/s10618-026-01216-9}

\bibitem[{{Protocol Support Team}(2025)}]{r05}
{Protocol Support Team} (2025) Pectra mainnet announcement. Ethereum Foundation
  Blog, \urlprefix\url{https://blog.ethereum.org/2025/04/23/pectra-mainnet}

\bibitem[{Qureshi et~al(2020)Qureshi, Han, Fapohunda, Abariga, Wilson, and
  Li}]{r28}
Qureshi R, Han G, Fapohunda K, et~al (2020) Authorship diversity among
  systematic reviews in eyes and vision. Systematic Reviews 9(1):192.
  \doi{10.1186/s13643-020-01451-1}

\bibitem[{Sch{\"a}r et~al(2026)Sch{\"a}r, Kosse, Rice, Shirakami, and
  Siridhasanakul}]{r03}
Sch{\"a}r F, Kosse A, Rice T, et~al (2026) The anatomy of stablecoin
  transactions. BIS Working Papers 1359, Bank for International Settlements,
  \urlprefix\url{https://www.bis.org/publications/working-paper-1359-anatomy-stablecoin-transactions}

\bibitem[{Singhal et~al(2025)Singhal, Ocampo-Espindola, Nikhil, Herzog, Kiss,
  and Li}]{r24}
Singhal B, Ocampo-Espindola JL, Nikhil KL, et~al (2025) Uncertainty
  quantification of network inference with data sufficiency. IEEE Transactions
  on Network Science and Engineering 12(5):3600--3610.
  \doi{10.1109/TNSE.2025.3563303}

\bibitem[{Tu et~al(2025)Tu, Stankovic, Neumann, and Gionis}]{r34}
Tu S, Stankovic A, Neumann S, et~al (2025) Optirefine: Densest subgraphs and
  maximum cuts with $k$ refinements. Data Mining and Knowledge Discovery
  39(6):82. \doi{10.1007/s10618-025-01142-2}

\bibitem[{Ved(2026)}]{r13}
Ved T (2026) {Ethereum}'s post-fusaka activity surge: The impact of address
  poisoning. Coin Metrics State of the Network, no. 349,
  \urlprefix\url{https://www.talos.com/insights/state-of-the-network-349}

\bibitem[{Vogelsteller and Buterin(2015)}]{r09}
Vogelsteller F, Buterin V (2015) {ERC-20}: Token standard. Ethereum Improvement
  Proposals, no. 20, \urlprefix\url{https://eips.ethereum.org/EIPS/eip-20}

\bibitem[{Zhang et~al(2026)Zhang, Chen, Zhu, Huang, Duan, and Wang}]{r17}
Zhang S, Chen B, Zhu S, et~al (2026) Measuring stablecoin activity under hybrid
  accounts: Classification, counting granularity, and out-of-time stability on
  {Ethereum}. \urlprefix\url{https://arxiv.org/abs/2612.22128v1},
  \eprint{2612.22128v1}

\bibitem[{Zhu(2026)}]{r12}
Zhu Z (2026) Disentangling structural concentration from programmatic volume in
  {Ethereum} stablecoin transfer networks, 2020--2026: Intra-transaction
  netting, entity aggregation and preferential attachment. SSRN Electronic
  Journal, no. 7719738, \doi{10.2139/ssrn.7719738}

\end{thebibliography}
\end{document}